\documentclass[prd,aps,amsmath,amssymb,showpacs,showkeys,onecolumn]{revtex4-2}
\usepackage{tabularx}
\usepackage{graphicx}
\usepackage[varg]{txfonts}
\usepackage{subfigure}
\usepackage{multirow}

\usepackage[colorlinks=true,urlcolor=blue,linkcolor=red,citecolor=blue]{hyperref}

\begin{document}
	
	
\title{Quasinormal Modes of a Massive Scalar Field in Kalb-Ramond-ModMax Black Hole Spacetime}
	
\author{Xia-Tong Tan}  

\author{Yu Zhang} 
\email[Corresponding author: ]{zhangyu\_128@126.com}
\affiliation{Faculty of Science, Kunming University of Science and Technology, Kunming 650500, China}
	
	
\begin{abstract}
In this paper, we investigate the quasinormal modes (QNMs) of a massive scalar field in the background of a static, spherically symmetric Kalb-Ramond-ModMax (KR-ModMax) black hole. The spacetime is characterized by the mass parameter, the Lorentz-symmetry-breaking (LSB) parameter $\ell$, the ModMax deformation parameter $\gamma$, and a discrete sign parameter $\zeta$ that distinguishes two physically distinct branches: the ordinary branch and the phantom branch. We calculate the quasinormal frequencies using the WKB method combined with Pad\'e approximants and numerically simulate the time-domain evolution using a finite-difference method. The frequency-domain results are further validated by the time-domain analysis. We find that the scalar-field mass causes the effective potential to approach a nonzero constant at spatial infinity, thereby significantly modifying the boundary conditions of the spectrum and suppressing the damping rate. The LSB parameter shifts the spectrum through an overall rescaling of the asymptotically flat region, whereas the ModMax deformation parameter changes the structure of the potential barrier by modifying the effective charge term. The two branches exhibit qualitatively different spectral behaviors, particularly near the extremal-charge regime and in the phantom branch, reflecting the physical consequences of their distinct horizon structures and energy conditions. Our results provide a theoretical basis for understanding the dynamical stability of black holes in the presence of Lorentz-symmetry-breaking and ModMax corrections, as well as their potential observational signatures.
\end{abstract}
	
\maketitle
	
\allowdisplaybreaks
	
\section{Introduction}\label{sec:introduction}
Lorentz symmetry is one of the most fundamental symmetries in modern physics and underlies both general relativity and the Standard Model of particle physics~\cite{PhysRevD.80.015020,PhysRevD.109.045005,PhysRevD.55.6760,PhysRevD.69.105009}. However, from the perspective of quantum gravity, Lorentz invariance may not be strictly preserved at all energy scales~\cite{PhysRevD.67.023507,PhysRevD.102.026007,JACOBSON2006150,Mattingly2005,Moffat_2010,PhysRevLett.94.221302}. Candidate theories of quantum gravity, including string theory, loop quantum gravity, and noncommutative geometry, suggest that Lorentz symmetry may be spontaneously broken near the Planck scale or in the presence of specific background fields. In this context, the Kalb-Ramond field, a rank-two antisymmetric tensor field that naturally arises in string theory, plays an important role~\cite{ADDAZI2022103948,PhysRevD.9.2273,PhysRevD.39.683,Liu2025,PhysRevD.108.124004,Junior2025}. When this field acquires a nonzero vacuum expectation value, it selects a preferred spacetime direction, thereby spontaneously breaking Lorentz symmetry and inducing observable modifications to the spacetime geometry~\cite{Shi2025,Maluf2022}. Therefore, investigating black-hole solutions and their physical properties in Lorentz-symmetry-breaking backgrounds is of considerable theoretical interest for exploring possible quantum-gravity effects.

On the other hand, nonlinear electrodynamics plays an important role in describing the physics of strong electromagnetic fields~\cite{Afonso2018}. The recently proposed ModMax electrodynamics is the unique nonlinear extension of Maxwell theory that simultaneously preserves conformal invariance and electromagnetic duality~\cite{PhysRevD.102.121703}. The theory introduces a dimensionless deformation parameter and smoothly reduces to standard Maxwell theory in the weak-field limit, while exhibiting novel physical features in the strong-field regime. Coupling ModMax electrodynamics to gravity in the presence of a Lorentz-symmetry-breaking Kalb-Ramond background gives rise to a new class of static, spherically symmetric black-hole solutions. These solutions are governed by both the Lorentz-symmetry-breaking and ModMax deformation parameters, and exhibit significant differences from black holes in standard Einstein-Maxwell theory in terms of their spacetime structure, number of horizons, and energy conditions~\cite{SEKHMANI2025102079}. In particular, the solutions contain a discrete sign parameter that gives rise to two physically distinct branches that cannot be continuously connected to each other: one branch reduces to the Reissner-Nordström (RN) black hole for $\ell=0$ and $\gamma=0$, and further reduces to the Schwarzschild black hole in the absence of charge, whereas the other exhibits phantom-matter behavior and violates the usual energy conditions.

The response of black holes to perturbations is central to understanding their stability and dynamical properties~\cite{RevModPhys.83.793,Berti_2009,Kokkotas1999}. When perturbed by an external field or a test particle, a black hole undergoes a relaxation phase characterized by oscillations at a set of characteristic frequencies, known as quasinormal modes (QNMs)~\cite{Berti_2026}. The quasinormal frequencies are determined solely by the black-hole parameters and the properties of the perturbing field, independent of the initial perturbation, and are therefore regarded as carrying fingerprint information about the geometry of the black-hole spacetime~\cite{Sanchez2011}. With the development of gravitational-wave astronomy, theoretical studies of QNMs have provided important foundations for black-hole spectroscopy~\cite{PhysRevD.108.104027}. For massive scalar-field perturbations, the presence of a nonzero potential plateau at spatial infinity leads to boundary conditions that are fundamentally different from those for massless fields and may significantly alter the spectral structure. Therefore, placing a massive scalar field in a black-hole spacetime sourced by a Kalb–Ramond field and ModMax nonlinear electrodynamics not only provides a means of probing the imprints of the underlying theoretical parameters but also helps elucidate the response of black holes in more complex gravitational environments.

The main aim of this work is to investigate the quasinormal modes of a massive scalar test field in the Kalb-Ramond-ModMax black-hole spacetime in the presence of both Lorentz-symmetry-breaking and ModMax corrections. We first derive the radial perturbation equation and the corresponding effective potential and analyze the effects of the model parameters on the potential. We then compute the quasinormal frequencies using the sixth-order WKB method combined with Padé approximants and validate the results through direct time-domain integration. On this basis, we systematically investigate the effects of the scalar-field mass, the Lorentz-symmetry-breaking parameter, the ModMax deformation parameter, and the discrete sign parameter on the spectrum, with particular attention to the possible qualitative differences between the two branches. These results may provide insights into the dynamical behavior of black holes in Kalb-Ramond-ModMax backgrounds, and offer a theoretical reference for probing Lorentz symmetry through gravitational-wave observations.

The remainder of this paper is organized as follows. In Sec.~\ref{sec.ext}, we present the Kalb-Ramond-ModMax black-hole solution and the conditions for the existence of horizons. In Sec.~\ref{sec.scalar}, we derive the radial equation and effective potential for the massive scalar field and analyze their parameter dependence.  In Sec.~\ref{sec:qnm}, we employ the WKB method combined with Padé approximants to compute the quasinormal frequencies.  In Sec.~\ref{time domain}, we present the time-domain evolution obtained from numerical simulations using the finite-difference method and compare the results with those in the frequency-domain. Finally, Sec. \ref{conclusion} discusses the results and summarizes our conclusions.

Throughout this paper, we adopt geometrized units with $c=G=1$, set the mass parameter to $M=1$, and use the metric signature $(-,+,+,+)$.

\section{Kalb-Ramond-ModMax black hole solution and horizon existence conditions}\label{sec.ext}
\subsection{Kalb-Ramond-ModMax black holes}
We consider a static, spherically symmetric black-hole geometry arising from Einstein gravity coupled simultaneously to a Kalb-Ramond (KR) field and ModMax nonlinear electrodynamics (NED). This framework combines Lorentz-symmetry-breaking (LSB) effects originating from string theory with ModMax nonlinear electrodynamics, a nonlinear extension of Maxwell theory~\cite{PhysRevD.102.121703,SEKHMANI2025102079}. The static, spherically symmetric metric of the Kalb-Ramond-ModMax black hole solution is given by~\cite{SEKHMANI2025102079}:
\begin{equation}
	ds^2 = -f(r)dt^2 + f^{-1}(r)dr^2 + r^2 d\Omega^2,
	\label{eq:metric}
\end{equation}
where
\begin{equation}
	f(r) = \frac{1}{1-\ell} - \frac{2M}{r} + \frac{\zeta Q^2 e^{-\gamma}}{(1-\ell)^2 r^2}.
	\label{eq:fr}
\end{equation}
Here, $M$ denotes the black-hole mass, $\ell$ is the Lorentz-symmetry-breaking (LSB) parameter, $\gamma$ is the ModMax deformation parameter, and $\zeta$ is a discrete sign parameter taking the values $\zeta=\pm1$. The $\zeta=+1$ case corresponds to the ordinary branch, for which the metric possesses both a Cauchy horizon and an event horizon. The $\zeta=-1$ case corresponds to the phantom branch, which admits only a single horizon and violates the weak, null, and strong energy conditions, reflecting the behavior of genuine phantom matter~\cite{SEKHMANI2025102079,mq5t-7sj4}. The asymptotic structure of the spacetime is determined by
\begin{equation}
	\lim_{r\to\infty} f(r) = \frac{1}{1-\ell},
	\label{eq:asymptotic}
\end{equation}
and for $\ell<1$, the geometry remains asymptotically flat up to a constant rescaling, with the curvature invariants retaining their standard $1/r$ falloff. In the limit $\ell \to 0$ and $\gamma \to 0$, the ordinary branch smoothly reduces to the Reissner-Nordström black hole solution, for $Q = 0$, it further reduces to the Schwarzschild solution. In contrast, the phantom branch represents a novel class of solutions with no direct counterpart in standard Einstein-Maxwell theory~\cite{mq5t-7sj4}. The discrete nature of the sign parameter $\zeta=\pm1$ implies that the two sectors cannot be connected by a continuous deformation and must instead be distinguished by qualitative features, such as the presence or absence of horizons, as well as by their differences from the Schwarzschild and Reissner-Nordström black holes.

\subsection{Conditions for the Existence of Horizons}
The horizons of the Kalb-Ramond-ModMax black hole are determined by the roots of $f(r)=0$, which are given by
\begin{equation}
	r_\pm=M(1-\ell)\pm \sqrt{M^2(1-\ell)^2-\frac{\zeta Q^2e^{-\gamma}}{1-\ell}},
\end{equation}
and the condition for the existence of horizons is
\begin{equation}
	M^2(1-\ell)^3 \geq \zeta Q^2e^{-\gamma}.
\end{equation}
For $\zeta=+1$, the critical condition for the existence of horizons is
\begin{equation}
	Q_{\rm ext}=M\sqrt{(1-\ell)^{3}e^{\gamma}}.
\end{equation}
\begin{figure}[htbp]
	\centering
	\includegraphics[width=0.5\linewidth]{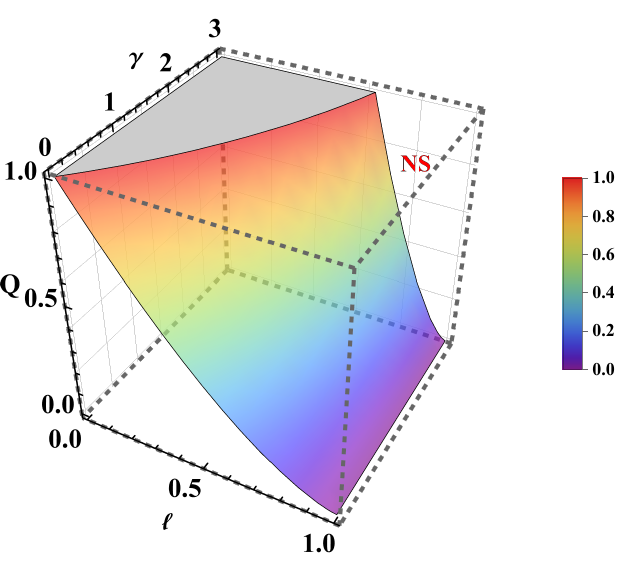}
	\caption{Critical behavior of the ordinary branch ($\zeta=+1$) for $Q\in [0,1]$, $\ell<1$, and $M=1$.}
	\label{fig.ext}
\end{figure}
The critical behavior of the ordinary branch is illustrated in Fig.~\ref{fig.ext}. Fixing the charge range to $Q\in [0,1]$ and taking $\ell<1$, the corresponding range of the ModMax deformation parameter is
\begin{equation}
	\gamma \geq -\ln{\frac{M^2(1-\ell)^3}{Q^2} }.
\end{equation}
When $Q\leq Q_{\rm ext}$, horizons exist, corresponding to the region inside the critical surface in the three-dimensional parameter space. By contrast, for $Q>Q_{\rm ext}$, no horizon exists, corresponding to the region outside the critical surface, and the spacetime contains a naked singularity (NS).

For the phantom branch ($\zeta=-1$), when $\ell<1$, a horizon always exists for arbitrary values of $\gamma$ and $Q$, and the solution possesses a single horizon, as shown in Ref.~\cite{mq5t-7sj4}. In the following sections, we investigate how the distinct structures of these two branches affect the quasinormal modes of a massive scalar field and examine the dependence of the quasinormal frequencies on the model parameters.

\section{Massive Scalar Field}\label{sec.scalar}
In this work, we investigate perturbations of a massive scalar field $\Phi$ in the Kalb-Ramond-ModMax black-hole spacetime and explore its response. The generally covariant Klein-Gordon (KG) equation for the scalar field is given by~\cite{Kraniotis_2016,Bezerra_2014,SEKHMANI2025102157,PhysRevD.110.044040}:
\begin{equation}\label{KGeq}
	\Box\Phi =\frac{1}{\sqrt{-g}}\partial_\nu(g^{\mu\nu}\sqrt{-g}\partial_\mu\Phi)=\mu^2\Phi ,
\end{equation}
where $g_{\mu\nu}$ denotes the background metric. Taking advantage of the spherical symmetry of the spacetime, the perturbation field can be separated in the form~\cite{doi:10.1142/S021773232350102X,doi:10.1142/S0219887824502426}:
\begin{equation}\label{fileq}
	\Phi(t,r,\theta,\phi) = \frac{1}{r} \Psi(t,r)Y_{l m}(\theta,\phi),\quad \Psi(t,r)=\psi(r)e^{-i\omega t},
\end{equation}
Substituting Eq.~\eqref{fileq} into Eq.~\eqref{KGeq} and using the eigenvalue equation for the spherical harmonics~\cite{Deng2026},
\begin{equation}
	\nabla_{\Omega}^2 Y_{lm} =\frac{1}{\sin\theta}\partial_\theta(\sin\theta\partial_\theta Y_{lm})+\frac{1}{\sin^2\theta}\partial_\phi^2 Y_{lm}= -l(l+1) Y_{lm} ,
\end{equation}
we obtain the radial equation
\begin{equation}
	f^2(r)\psi''+f(r)f'(r)\psi' + \left[\omega^2 - V_{\rm eff}(r)\right]\psi = 0 ,
\end{equation}
Introducing the tortoise coordinate $r_*$, defined by $dr_* = \frac{dr}{f(r)}$, the radial equation can be cast into the Schrödinger-like form
\begin{equation}\label{tortoise}
	\frac{d^2\psi}{dr_*^2} + \left[\omega^2 - V_{\rm eff}(r)\right]\psi = 0 ,
\end{equation}
where the effective potential is given by
\begin{equation}\label{potential}
	V_{\rm eff}(r) = f(r)\left[\frac{l(l+1)}{r^2} + \frac{f'(r)}{r} + \mu^2\right].
\end{equation}

\begin{figure}[htbp]
	\centering	
	\begin{minipage}{0.3\textwidth}
		\centering
		\includegraphics[width=\linewidth]{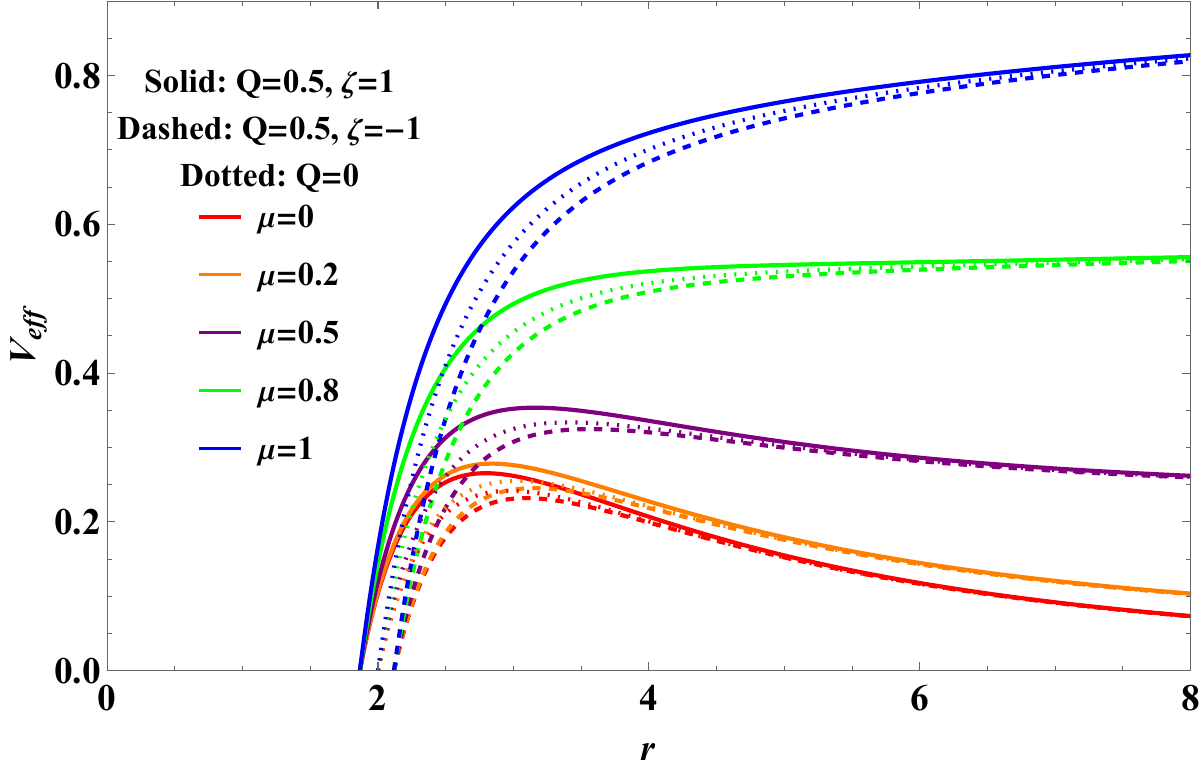}
		\medskip
	\end{minipage}
	\hfill
	\begin{minipage}{0.3\textwidth}
		\centering
		\includegraphics[width=\linewidth]{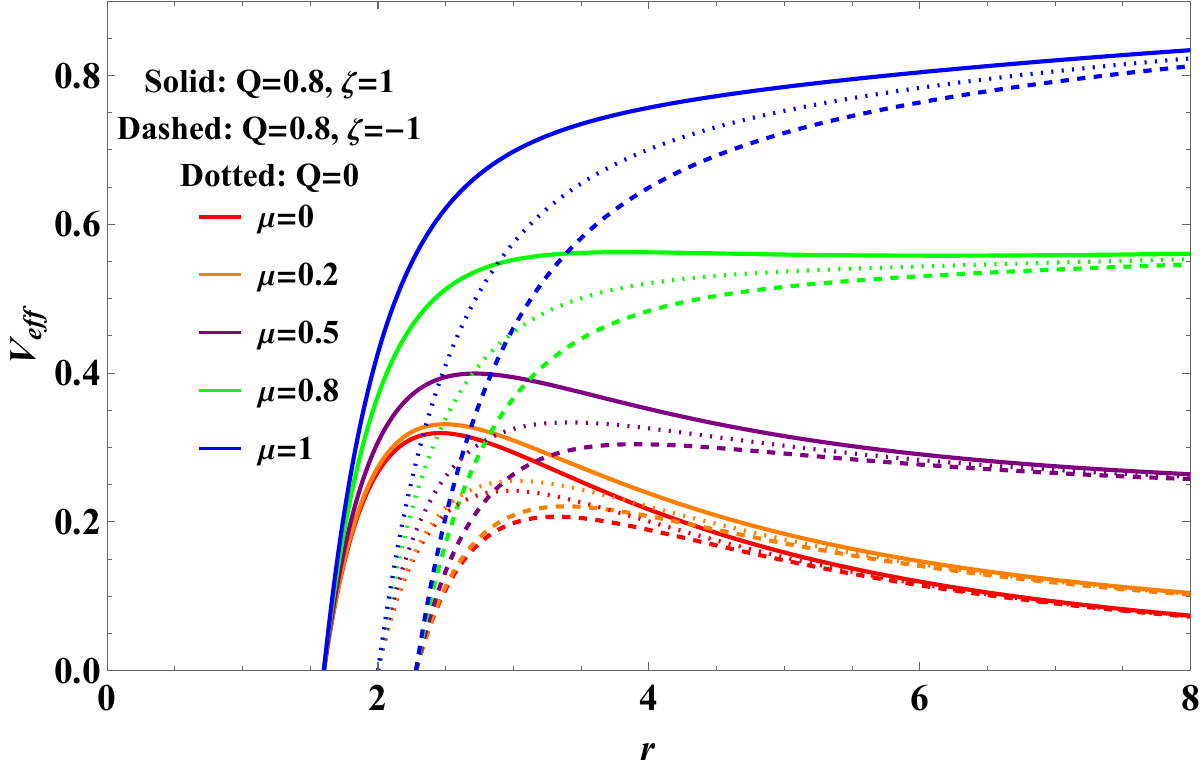}
		\medskip
	\end{minipage}
	\hfill
	\begin{minipage}{0.3\textwidth}
		\centering
		\includegraphics[width=\linewidth]{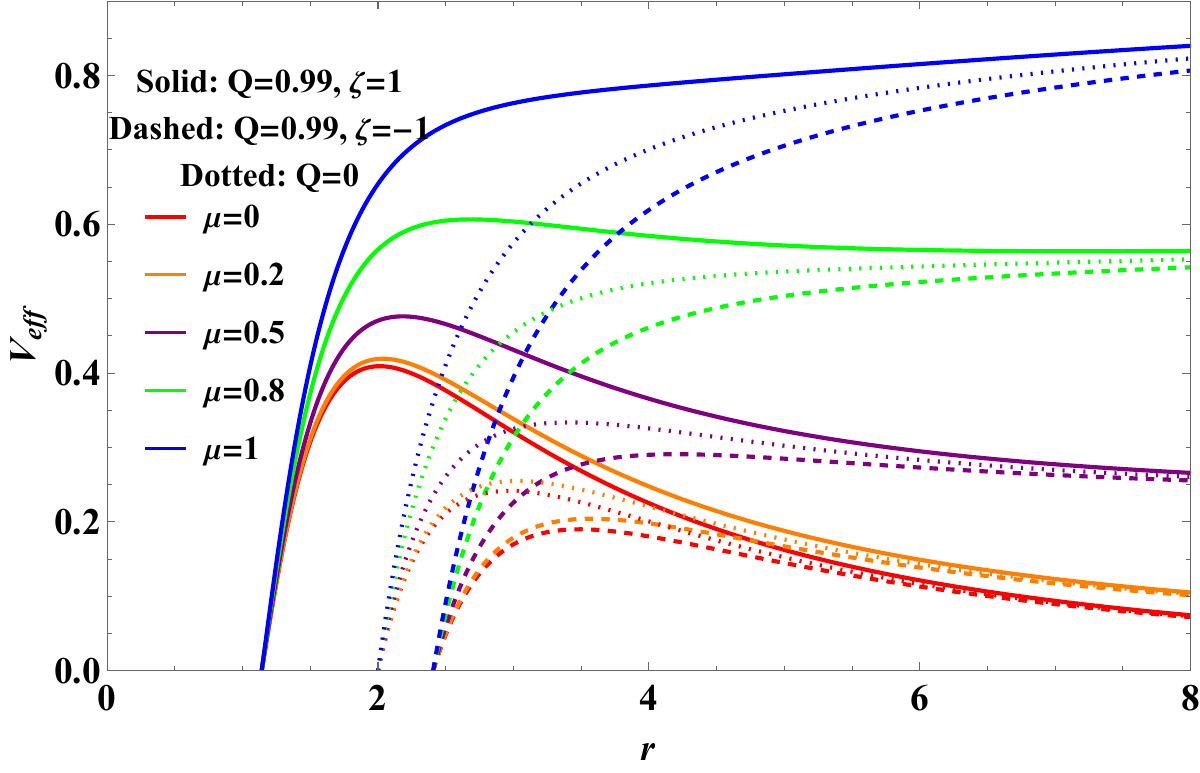}
		\medskip
	\end{minipage}
	\caption{Effective potentials for parameters $\ell=0$, $\gamma=0$, $l=2$, and $\mu\in[0,1]$. Solid lines: ordinary branch; dashed lines: phantom branch; dotted lines: Schwarzschild spacetime ($Q=0$). Left panel: $Q=0.5$; middle panel: $Q=0.8$; right panel: $Q=0.99$.}
	\label{fig2}
\end{figure}
When $\ell=0$, $\gamma=0$, and $Q\neq0$, the ordinary branch of the Kalb-Ramond-ModMax black hole reduces to the Reissner-Nordström (RN) black hole, while for $\ell=0$, $\gamma=0$, and $Q=0$, it further reduces to the Schwarzschild black hole. The corresponding effective potentials are shown in Fig.~\ref{fig2}, where the solid and dashed lines represent the ordinary and phantom branches, respectively, while the dotted lines denote the effective potential of the Schwarzschild black hole. In this work, we investigate the effective potentials of a massive scalar field for the two branches and compare them with those of the Schwarzschild and RN black holes recovered in the corresponding standard limits. We analyze the effects of the model parameters and the scalar-field mass on the height and location of the potential peak, as well as the variation of the peak structure between the two branches. Since the structure of the effective potential directly determines the properties of the quasinormal spectrum, variations in the potential peak can consequently lead to changes in the quasinormal frequencies.

As can be seen from Fig.~\ref{fig2}, the effective potentials of the ordinary and phantom branches lie on opposite sides of that of the Schwarzschild black hole, with the peak heights ordered from highest to lowest as follows: the ordinary branch, the Schwarzschild spacetime, and the phantom branch. As the scalar-field mass increases, the height of the potential peak increases. With increasing charge, the effective potentials of both the ordinary and phantom branches progressively deviate from the Schwarzschild case. Overall, when $\ell=0$ and $\gamma=0$, the ordinary and phantom branches exhibit consistent trends in response to variations in the relevant parameters.

\begin{figure}[htbp]
	\centering
	\begin{minipage}{0.48\textwidth}
		\centering
		\includegraphics[width=\linewidth]{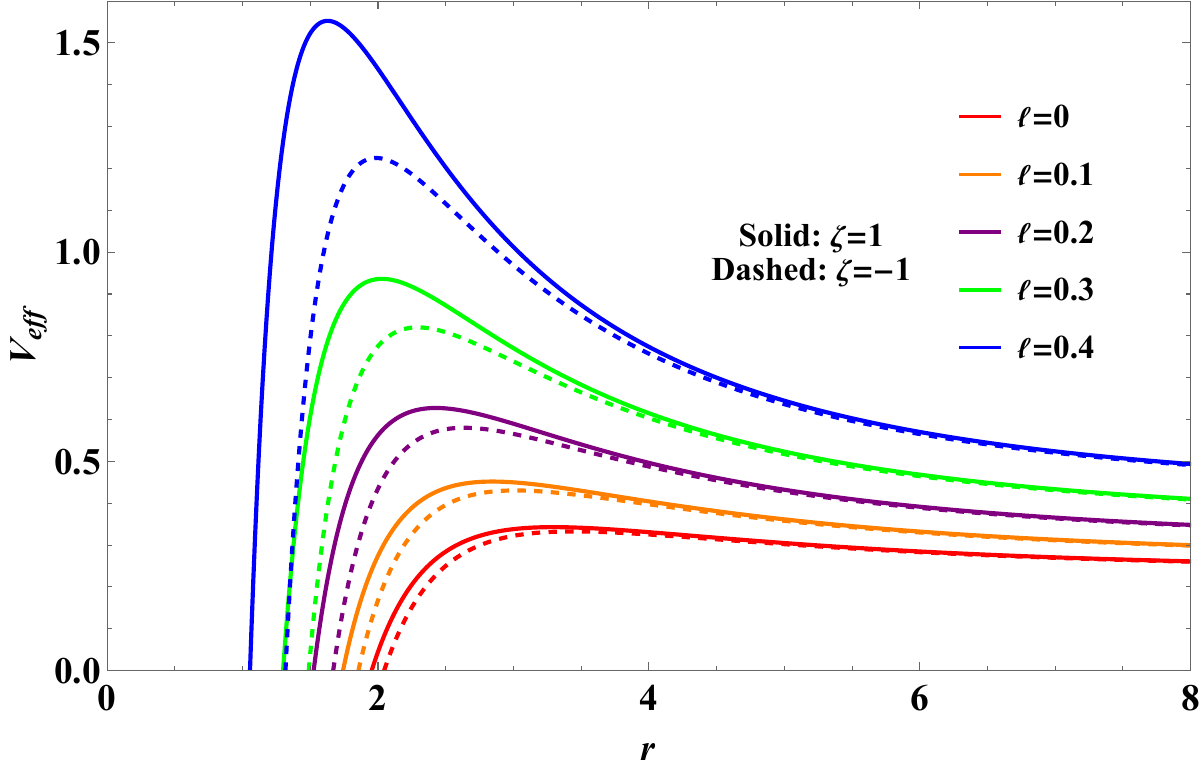}
	\end{minipage}
	\hfill
	\begin{minipage}{0.48\textwidth}
		\centering
		\includegraphics[width=\linewidth]{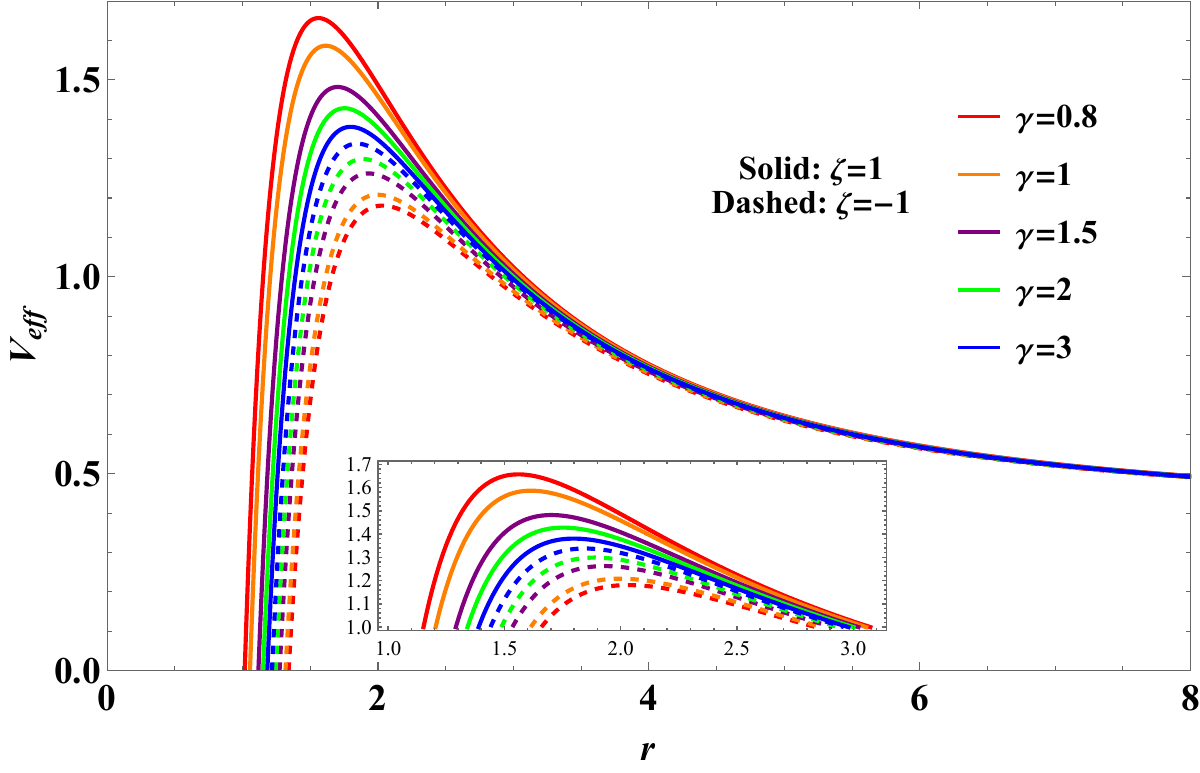}
	\end{minipage}	
	\caption{Effective potentials for the ordinary and phantom branches ($\mu=0.5$, $l=2$, $Q=0.5$). Left panel: $\gamma=1$. Right panel: $\ell=0.4$.}
	\label{fig3}
\end{figure}

When $\ell\neq0$, $\gamma\neq0$, and $Q\neq0$, the Kalb-Ramond-ModMax black hole does not reduce to the Schwarzschild or Reissner-Nordström (RN) black holes. Fixing $\mu=0.5$, $l=2$, and $Q=0.5$, we plot the effective potentials for $\gamma=1$ with $\ell\in[0,0.4]$ and for $\ell=0.4$ with $\gamma\in[0.8,3]$, as shown in Fig.~\ref{fig3}. In the left panel of Fig.~\ref{fig3}, as the Lorentz-symmetry-breaking (LSB) parameter $\ell$ increases, the potential peaks of both the ordinary and phantom branches shift upward, with the peak of the ordinary branch remaining higher than that of the phantom branch. In the right panel of Fig.~\ref{fig3}, as the ModMax deformation parameter $\gamma$ increases, the potential peak of the ordinary branch shifts downward, whereas that of the phantom branch shifts upward. Variations in the potential peak consequently lead to changes in the quasinormal modes of the black hole. In the following section, we focus on how these changes in the effective potential affect the quasinormal frequencies.
	
\section{Quasinormal Modes}\label{sec:qnm}
Quasinormal modes are a class of damped oscillatory modes exhibited by black holes or other compact objects in the late-time stage following an external perturbation~\cite{Carullo2025,PhysRevD.108.124032,Bucciotti2024,Livine_2024,PhysRevD.110.124064,Amado2024,Wang2024}. The quasinormal frequencies are written as $\omega=\omega_R+i\omega_I$, with $\omega_I<0$, where the real part $\omega_R$ characterizes the oscillation frequency, while the imaginary part $\omega_I$ characterizes the damping. The magnitude of the imaginary part $|\omega_I|$, determines the damping rate: a larger $|\omega_I|$ corresponds to faster damping, whereas a smaller $|\omega_I|$ indicates slower damping~\cite{Deng2026}. The damping of quasinormal modes refers to the exponential decay of the amplitude of gravitational waves radiated by a black hole following a perturbation, with $|\omega_I|$ characterizing the damping rate~\cite{PANOTOPOULOS2025139769}.
	
In this section, we employ the WKB method~\cite{PhysRevD.35.3621,KDKokkotas_1991} combined with Pad\'e approximants~\cite{PhysRevD.96.024011,PhysRevD.100.124006,Konoplya_2019,PhysRevD.101.024008} to calculate the quasinormal frequencies of a massive scalar field in the Kalb-Ramond-ModMax black-hole spacetime. The WKB method has been developed to the 13th order and beyond. Although higher-order WKB formulas can provide highly accurate results over a broader range of parameters, their expressions are extremely lengthy and their numerical implementation is considerably more complicated. To achieve a balance between computational efficiency and accuracy, we adopt the sixth-order WKB approximation as the baseline and employ Pad\'e approximants to resum the WKB series, thereby effectively extending the accuracy to a level comparable to that of the 13th-order WKB approximation.

\subsection{WKB Method}
The quasinormal frequencies are given by the following $m$-th-order WKB formula~\cite{PhysRevD.96.024011}:
\begin{equation}
	\frac{i(\omega^2 - V_0)}{\sqrt{-2V_0^{(2)}}} - \sum_{k=2}^{m} \Lambda_k = n + \frac12,
	\label{eq:WKB}
\end{equation}
where $V_0$ denotes the value of the effective potential at its maximum, $V_0^{(2)}$ is the second derivative of the effective potential evaluated at the maximum, $\Lambda_k$ represents the $k$th-order WKB correction term, and $n=0,1,2,\dots$ is the overtone number. The WKB method generally provides good accuracy for large angular quantum numbers $l$ and overtone numbers satisfying $n\leq l$. In the present calculations, we mainly employ the sixth-order and higher-order WKB methods to compute the quasinormal frequencies.

\subsection{Pad\'e Approximation}
Since the WKB series is generally asymptotic rather than convergent, simply increasing the WKB order does not necessarily improve the accuracy. To overcome this limitation, we employ the Pad\'e approximation method. Treating the squared frequency as a polynomial in a formal parameter $\epsilon$, we express it as
\begin{equation}
	P_k(\epsilon)=\omega^2 = V_0 -i \sqrt{-2V_0^{(2)}}\left[ \sum_{i=2}^{k} \Lambda_i\, \epsilon^i + \left(n+\frac12\right) \right].
	\label{eq:WKBpk}
\end{equation}
The polynomial $P_k(\epsilon)$ can be expressed as
\begin{equation}\label{eq:P}
	P_k(\epsilon)=\sum_{j=0}^m c_j\epsilon^j,
\end{equation}
The $[n/m]$ Pad\'e approximant of the polynomial $P_k(\epsilon)$ is defined as the following rational function~\cite{Konoplya_2019}:
\begin{equation}
	P_{n/m}(\epsilon)=\frac{Q_m(\epsilon)}{R_n(\epsilon)}=\frac{\sum_{j=0}^m a_j\epsilon^j}{1+\sum_{j=1}^n b_j\epsilon^j},
	\label{eq:pade_def}
\end{equation}
which satisfies
\begin{equation}
	P_k(\epsilon)-\frac{Q_m(\epsilon)}{R_n(\epsilon)}=O(\epsilon^{k+1}),\qquad k=m+n.
	\label{eq:order}
\end{equation}
After solving for the coefficients $a_j$ and $b_j$, the Pad\'e approximant takes the explicit form
\begin{equation}
	P_{n/m}(\epsilon)=\frac{a_0+a_1\epsilon+\cdots+a_m\epsilon^m}
	{1+b_1\epsilon+\cdots+b_n\epsilon^n}.
	\label{eq:pade_explicit}
\end{equation}
Setting $\epsilon=1$ then yields the resummed approximation to the squared frequency,
\begin{equation}
	\omega^2\approx P_{n/m}(1).
\end{equation}
Thus, by constructing the Pad\'e rational approximant $P_{n/m}(\epsilon)$ and evaluating it at $\epsilon=1$, we obtain an improved approximation to the squared frequency. The Pad\'e approximation effectively resums the divergent WKB series, allowing higher-order WKB information to be incorporated while maintaining numerical stability and reliability. Previous studies have shown that the Pad\'e approximation can significantly improve the accuracy of the WKB method, particularly for low angular quantum numbers and high overtones.

For a single Pad\'e approximant, the quasinormal frequency is typically obtained by setting $m=n$. To further reduce the systematic error associated with a single Pad\'e approximant, we adopt the Pad\'e averaging procedure. For a given order $k$, we calculate $P_{n/m}(1)$ for all $(n,m)$ combinations satisfying $m+n=k$ and take their average, denoted by $\bar{\omega}$, as the Pad\'e-averaged quasinormal frequency at that order. We further define the standard deviation as an estimate of the uncertainty:
\begin{equation}
	\delta=\sqrt{\frac{1}{k-1} \sum_{i=1}^{k} (\left| \omega_i - \bar{\omega} \right|)^2}.
\end{equation}

When performing the calculation, special attention must be paid to the boundary conditions for the massive scalar field. At the event horizon ($r_* \to -\infty$), the wave is required to be purely ingoing, with no outgoing component propagating from the horizon~\cite{PhysRevD.88.024054,PANOTOPOULOS2025139769,Wang_2025}:
\begin{equation}
	\psi(r_*) \sim e^{-i\omega r_*}, \qquad r_* \to -\infty.
	\label{eq:bc_horizon}
\end{equation}
At spatial infinity ($r_* \to +\infty$), the wave is required to be purely outgoing, with no incoming component propagating from infinity. For a massive scalar field in a nonstandard asymptotically flat spacetime, the effective potential in Eq.~\eqref{potential} approaches a constant at spatial infinity,
\begin{equation}
	V_\infty = \lim_{r\to\infty} V(r) = \frac{\mu^2}{1-\ell},
\end{equation}
and the corresponding asymptotic solution is
\begin{equation}
	\psi(r_*) \sim e^{i\sqrt{\omega^2 - V_\infty}\, r_*}, \qquad r_* \to +\infty.
	\label{eq:bc_infinity_massive}
\end{equation}
When $V_\infty = 0$, the above expression reduces to the standard purely outgoing-wave boundary condition in an asymptotically flat spacetime~\cite{Berti_2009,Shi2026,CHEN2025139228}:
\begin{equation}
	\psi(r_*) \sim e^{i\omega r_*}, \qquad r_* \to +\infty.
	\label{eq:bc_infinity_standard}
\end{equation}
Together, Eqs.~\eqref{eq:bc_horizon} and \eqref{eq:bc_infinity_massive} (or Eq.~\eqref{eq:bc_infinity_standard}) determine the discrete complex quasinormal frequencies $\omega = \omega_R + i\omega_I$, with $\omega_I<0$.

Since the effective potential approaches $V_\infty = \frac{\mu^2}{1-\ell}$ at spatial infinity, the asymptotic solution corresponds to an oscillatory outgoing wave when $\omega^2 > V_\infty$. When $\omega^2 < V_\infty$, the asymptotic solution becomes exponentially decaying, and the corresponding modes do not constitute quasinormal modes in the usual sense. We therefore consider only the modes satisfying $
|\omega_R|^2 + |\omega_I|^2 > \frac{\mu^2}{1-\ell}$. In the limits $\ell \to 0$ and $\gamma \to 0$, the ordinary branch ($\zeta=1$) smoothly reduces to the Reissner-Nordström (RN) black hole solution, and further reduces to the Schwarzschild solution when $Q=0$. In contrast, the phantom branch ($\zeta=-1$) represents a distinct class of solutions with no direct counterpart in standard Einstein-Maxwell theory. We calculate the quasinormal frequencies of both branches using the WKB approximation combined with the Pad\'e averaging method, as presented in Tables~\ref{table1} and \ref{table2}. A comparison between Tables~\ref{table1} and \ref{table2} shows that the quasinormal frequencies of the phantom branch differ substantially from those of the standard Schwarzschild and RN black holes. In particular, the two branches exhibit pronounced differences in their quasinormal spectra for massive scalar fields, although they display qualitatively consistent overall trends.

A comparison shows that, when $Q=0$, the quasinormal frequencies of both branches reduce to those of the Schwarzschild black hole. As the scalar-field mass increases, both the real and imaginary parts of the quasinormal frequencies of the Schwarzschild black hole increase, while the magnitude of the imaginary part decreases. When $Q\neq0$, the quasinormal frequencies of the ordinary branch reduce to those of the Reissner-Nordström (RN) black hole, whereas the phantom branch exhibits a distinct spectral behavior. As the charge $Q$ increases, the real part of the quasinormal frequency of the RN black hole increases, while the imaginary part decreases. However, for a massless field, the imaginary part exhibits an increasing trend as $Q$ approaches its critical value, consistent with the result reported in Ref.~\cite{PhysRevD.96.024011}. In the phantom branch, the real part of the quasinormal frequency decreases, whereas the imaginary part increases with increasing charge $Q$. As the scalar-field mass increases, both the real and imaginary parts of the quasinormal frequencies increase for both branches.

\begin{table}[ht]
	\centering	
	\caption[]{Quasinormal spectrum of scalar perturbations for the ordinary branch ($\zeta=1$) of the KR-ModMax black hole, with $\ell=0$, $\gamma=0$, $l=2$, and $n=0$.}
		\begin{tabular*}{\textwidth}{@{\extracolsep\fill}cccccc@{\extracolsep\fill}} \hline
			$\mu$                & $Q$  & 6th WKB                    & 7th WKB                    & 12th pad\'e   average      & 13th   pad\'e  average     \\ \hline
			\multirow[t]{4}{*}{0}   & 0    & 0.483642 $-$   0.0967661 i & 0.483640 $-$   0.0967579 i & 0.483644 $-$   0.0967598 i & 0.483644 $-$   0.0967588 i \\
			& 0.5  & 0.505966 $-$   0.0979492 i & 0.505965 $-$   0.0979416 i & 0.505967 $-$   0.0979435 i & 0.505967 $-$   0.0979437 i \\
			& 0.8  & 0.553052 $-$   0.0983443 i & 0.553050 $-$   0.0983311 i & 0.553053 $-$   0.0983376 i & 0.553054 $-$   0.0983373 i \\
			& 0.99 & 0.621026 $-$   0.0902559 i & 0.621387 $-$   0.0927073 i & 0.621035 $-$   0.0902495 i & 0.621028 $-$   0.0902518 i \\
			\multirow[t]{4}{*}{0.5} & 0    & 0.564935 $-$   0.0676313 i & 0.564934 $-$   0.0676243 i & 0.564936 $-$   0.0676245 i & 0.564936 $-$   0.0676247 i \\
			& 0.5  & 0.581438 $-$   0.0715887 i & 0.581438 $-$   0.0715817 i & 0.581442 $-$   0.0715857 i & 0.581440 $-$   0.0715822 i \\
			& 0.8  & 0.617531 $-$   0.0774298 i & 0.617530 $-$   0.0774252 i & 0.617533 $-$   0.0774234 i & 0.617531 $-$   0.0774271 i \\
			& 0.99 & 0.671642 $-$   0.0775911 i & 0.671656 $-$   0.0777166 i & 0.671640 $-$   0.0775879 i & 0.671642 $-$   0.0775881 i \\
			\multirow[t]{4}{*}{0.6} & 0    & 0.602236 $-$   0.0528374 i & 0.602241 $-$   0.0528916 i & 0.602270 $-$   0.0528686 i & 0.602268 $-$   0.0528642 i \\
			& 0.5  & 0.616036 $-$   0.0582619 i & 0.616037 $-$   0.0582714 i & 0.616071 $-$   0.0582123 i & 0.616040 $-$   0.0582701 i \\
			& 0.8  & 0.647056 $-$   0.0668419 i & 0.647056 $-$   0.0668385 i & 0.647059 $-$   0.0668375 i & 0.647057 $-$   0.0668389 i \\
			& 0.99 & 0.694934 $-$   0.0708573 i & 0.694925 $-$   0.0707647 i & 0.694936 $-$   0.0708558 i & 0.694934 $-$   0.0708548 i\\ \hline
		\end{tabular*}\label{table1}	
\end{table}

\begin{table}[ht]
	\centering	
	\caption[]{Quasinormal spectrum of scalar perturbations for the phantom branch ($\zeta=-1$) of the KR-ModMax black hole, with $\ell=0$, $\gamma=0$, $l=2$, and $n=0$.}	
		\begin{tabular*}{\textwidth}{@{\extracolsep\fill}cccccc@{\extracolsep\fill}}	\hline
			$\mu$                & $Q$  & 6th WKB                    & 7th WKB                    & 12th   pad\'e  average     & 13th   pad\'e  average     \\ \hline
			\multirow[t]{4}{*}{0}   & 0    & 0.483642 $-$   0.0967661 i & 0.483640 $-$   0.0967579 i & 0.483644 $-$   0.0967598 i & 0.483644 $-$   0.0967588 i \\
			& 0.5  & 0.465030 $-$   0.0953909 i & 0.465028 $-$   0.0953823 i & 0.465033 $-$   0.0953843 i & 0.465032 $-$   0.0953834 i \\
			& 0.8  & 0.441086 $-$   0.0931683 i & 0.441084 $-$   0.0931586 i & 0.441089 $-$   0.0931597 i & 0.441089 $-$   0.0931599 i \\
			& 0.99 & 0.423787 $-$   0.0912785 i & 0.423785 $-$   0.0912678 i & 0.423790 $-$   0.0912697 i & 0.423790 $-$   0.0912692 i \\
			\multirow[t]{4}{*}{0.5} & 0    & 0.564935 $-$   0.0676313 i & 0.564934 $-$   0.0676243 i & 0.564936 $-$   0.0676245 i & 0.564936 $-$   0.0676247 i \\
			& 0.5  & 0.551557 $-$   0.0637968 i & 0.551556 $-$   0.0637902 i & 0.551556 $-$   0.0637901 i & 0.551559 $-$   0.0637907 i \\
			& 0.8  & 0.534957 $-$   0.0581614 i & 0.534956 $-$   0.0581567 i & 0.534959 $-$   0.0581572 i & 0.534959 $-$   0.0581559 i \\
			& 0.99 & 0.523466 $-$   0.0535934 i & 0.523466 $-$   0.0535922 i & 0.523469 $-$   0.0535923 i & 0.523469 $-$   0.0535908 i \\
			\multirow[t]{4}{*}{0.6} & 0    & 0.602236 $-$   0.0528374 i & 0.602241 $-$   0.0528916 i & 0.602270 $-$   0.0528686 i & 0.602268 $-$   0.0528642 i \\
			& 0.5  & 0.591241 $-$   0.0476173 i & 0.591259 $-$   0.0478398 i & 0.591367 $-$   0.0477241 i & 0.591374 $-$   0.0477234 i \\
			& 0.8  & 0.577255 $-$   0.0395708 i & 0.577401 $-$   0.0416407 i & 0.578261 $-$   0.0402252 i & 0.578238 $-$   0.0402196 i \\
			& 0.99 & 0.561973 $-$   0.0307112 i & 0.563359 $-$   0.0500226 i & 0.569533 $-$   0.0341609 i & 0.569521 $-$   0.0341464 i \\ \hline			
		\end{tabular*}\label{table2}		
\end{table}

\subsection{Fundamental Mode and High Overtones}
\begin{figure}[h]
	\centering
	\begin{minipage}{0.48\textwidth}
		\centering
		\includegraphics[width=\linewidth]{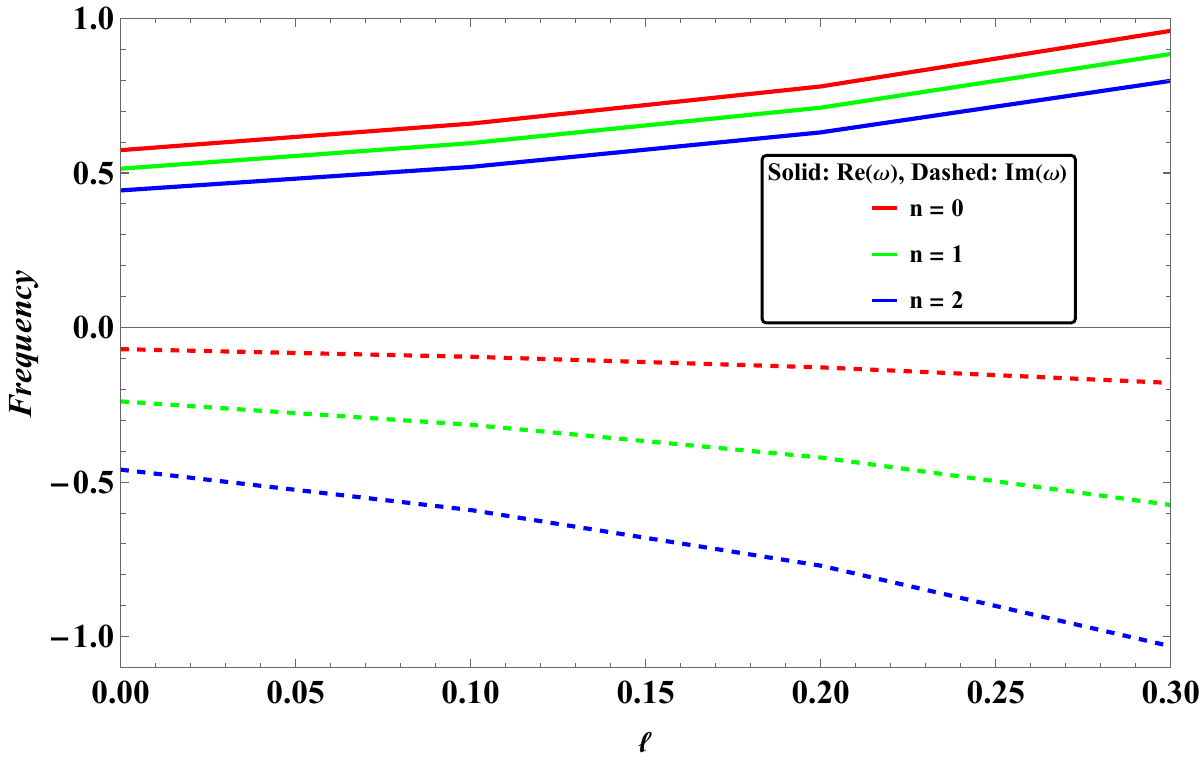}
	\end{minipage}
	\hfill
	\begin{minipage}{0.48\textwidth}
		\centering
		\includegraphics[width=\linewidth]{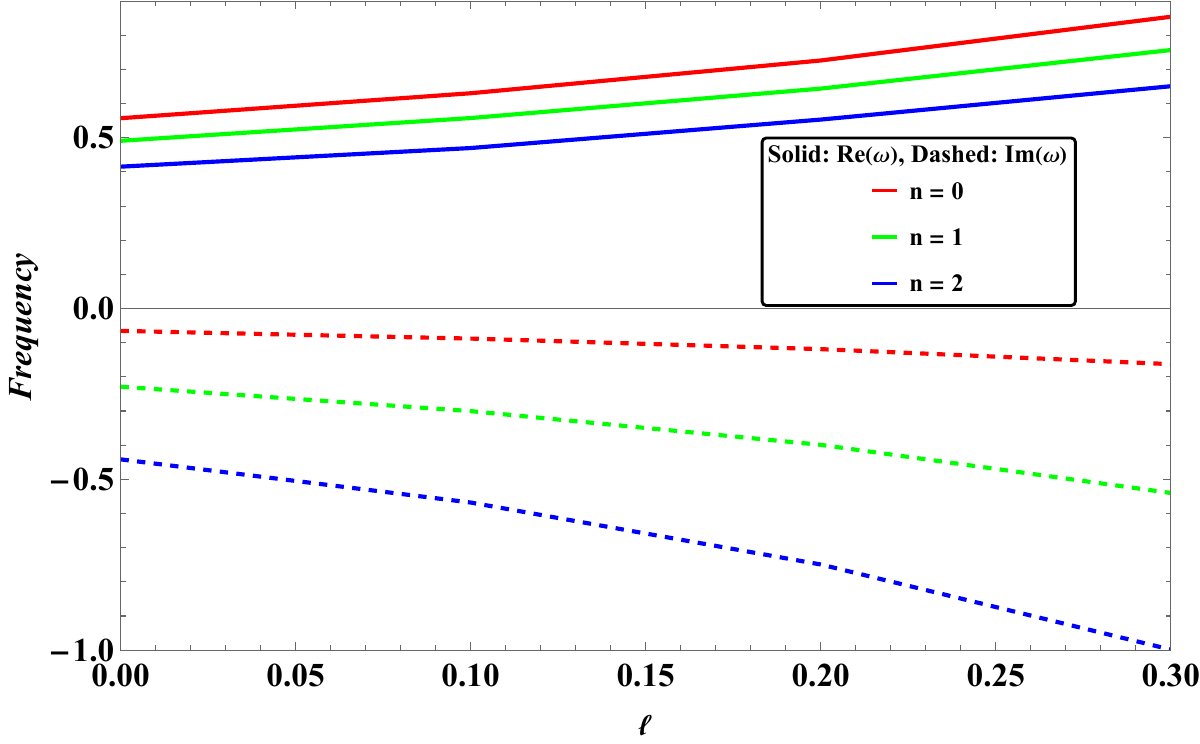}
	\end{minipage}
	\caption{Dependence of the real and imaginary parts of the quasinormal frequencies on $\ell$ for the fundamental mode and the first two overtones, with $Q=0.8$, $\gamma=1.5$, $l=2$, and $\mu=0.5$. Left panel: ordinary branch ($\zeta=1$). Right panel: phantom branch ($\zeta=-1$).}\label{elllist}
\end{figure}

In Fig.~\ref{elllist}, we show the dependence of the real and imaginary parts of the quasinormal frequencies on $\ell$ for the fundamental mode ($n=0$) and the first two overtones ($n=1,2$), with the parameters fixed at $Q=0.8$, $\gamma=1.5$, $l=2$, and $\mu=0.5$. The left panel corresponds to the ordinary branch ($\zeta=1$), while the right panel corresponds to the phantom branch ($\zeta=-1$). We observe clear monotonic behavior in both the real and imaginary parts as functions of $\ell$. As $\ell$ increases, the real parts of the quasinormal frequencies for both branches increase monotonically, whereas the imaginary parts decrease monotonically, indicating stronger oscillations and faster damping. As the overtone number $n$ increases, both the real and imaginary parts of the quasinormal frequencies for the two branches decrease, indicating that the oscillations become weaker while the damping becomes faster for high overtones.

In Tables~\ref{table3} and \ref{table4}, we calculate the quasinormal spectrum of scalar perturbations for different values of $\ell$ in the ordinary and phantom branches using the WKB approximation combined with the Pad\'e averaging method, with the parameters fixed at $\gamma=2$, $\mu=0.5$, $Q=0.8$, $l=2$, and $n=0$. We find that, for the fundamental mode, the real parts of the quasinormal frequencies in both branches increase monotonically with $\ell$, whereas the imaginary parts decrease monotonically, indicating stronger oscillations and faster damping. This result is consistent with the behavior observed in Fig.~\ref{elllist}.

\begin{table}[ht]
	\centering	
	\caption[]{Quasinormal spectrum of scalar perturbations for different values of $\ell$ in the ordinary branch ($\zeta=1$), with $\gamma=2$, $\mu=0.5$, $Q=0.8$, $l=2$, and $n=0$.}	
		\begin{tabular*}{\textwidth}{@{\extracolsep\fill}ccccc	@{\extracolsep\fill}}	\hline
			$\ell$ & 6th WKB                   & 7th WKB                   & 12th pad\'e   average     & 13th   pad\'e  average    \\ \hline
			0      & 0.570239 $-$ 0.068993   i & 0.570238 $-$ 0.068986   i & 0.570241 $-$ 0.068987   i & 0.570241 $-$ 0.068987   i \\
			0.2    & 0.767368 $-$ 0.126882   i & 0.767364 $-$ 0.126859   i & 0.767373 $-$ 0.126866   i & 0.767374 $-$ 0.126862   i \\
			0.4    & 1.192770 $-$ 0.252536   i & 1.192760 $-$ 0.252456   i & 1.192780 $-$ 0.252482   i & 1.192770 $-$ 0.252485   i \\
			0.5    & 1.667090 $-$ 0.376582   i & 1.668270 $-$ 0.381762   i & 1.667110 $-$ 0.376465   i & 1.667190 $-$ 0.376486   i\\	\hline			
		\end{tabular*}\label{table3}		
\end{table}

\begin{table}[h!]
	\centering	
	\caption[]{Quasinormal spectrum of scalar perturbations for different values of $\ell$ in the phantom branch ($\zeta=-1$), with $\gamma=2$, $\mu=0.5$, $Q=0.8$, $l=2$, and $n=0$.}	
		\begin{tabular*}{\textwidth}{@{\extracolsep\fill}ccccc@{\extracolsep\fill}}	\hline
			$\ell$ & 6th WKB                   & 7th WKB                   & 12th pad\'e   average     & 13th   pad\'e  average    \\ \hline
			0      & 0.560015 $-$ 0.066283   i & 0.559999 $-$ 0.066278   i & 0.560002 $-$ 0.066279   i & 0.560002 $-$ 0.066279   i \\
			0.2    & 0.734892 $-$ 0.120825   i & 0.734888 $-$ 0.120801   i & 0.734898 $-$ 0.120808   i & 0.734898 $-$ 0.120804   i \\
			0.4    & 1.058306 $-$ 0.234329   i & 1.058270 $-$ 0.234209   i & 1.058340 $-$ 0.234225   i & 1.058340 $-$ 0.234229   i \\
			0.5    & 1.327890 $-$ 0.343572   i & 1.327790 $-$ 0.343271   i & 1.328010 $-$ 0.343275   i & 1.328010 $-$ 0.343291   i\\	\hline			
		\end{tabular*}\label{table4}	
\end{table}

\begin{figure}[ht]
	\centering
	\begin{minipage}{0.48\textwidth}
		\centering
		\includegraphics[width=\linewidth]{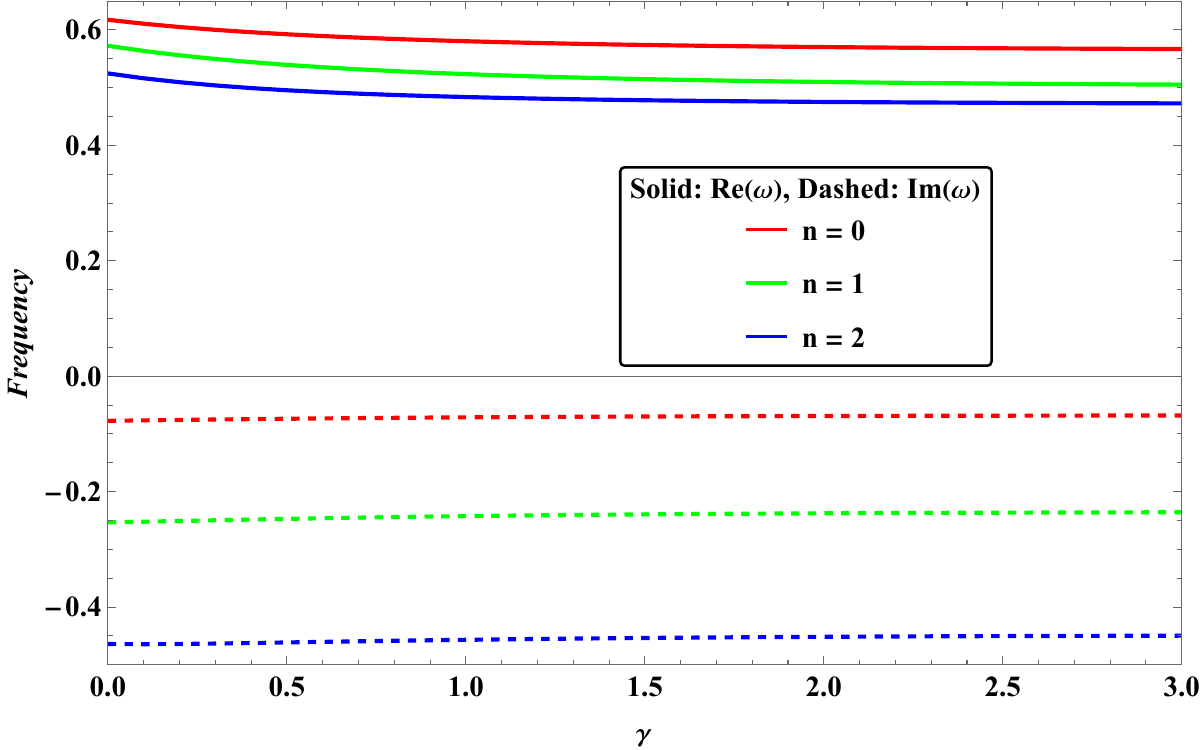}
	\end{minipage}
	\hfill
	\begin{minipage}{0.48\textwidth}
		\centering
		\includegraphics[width=\linewidth]{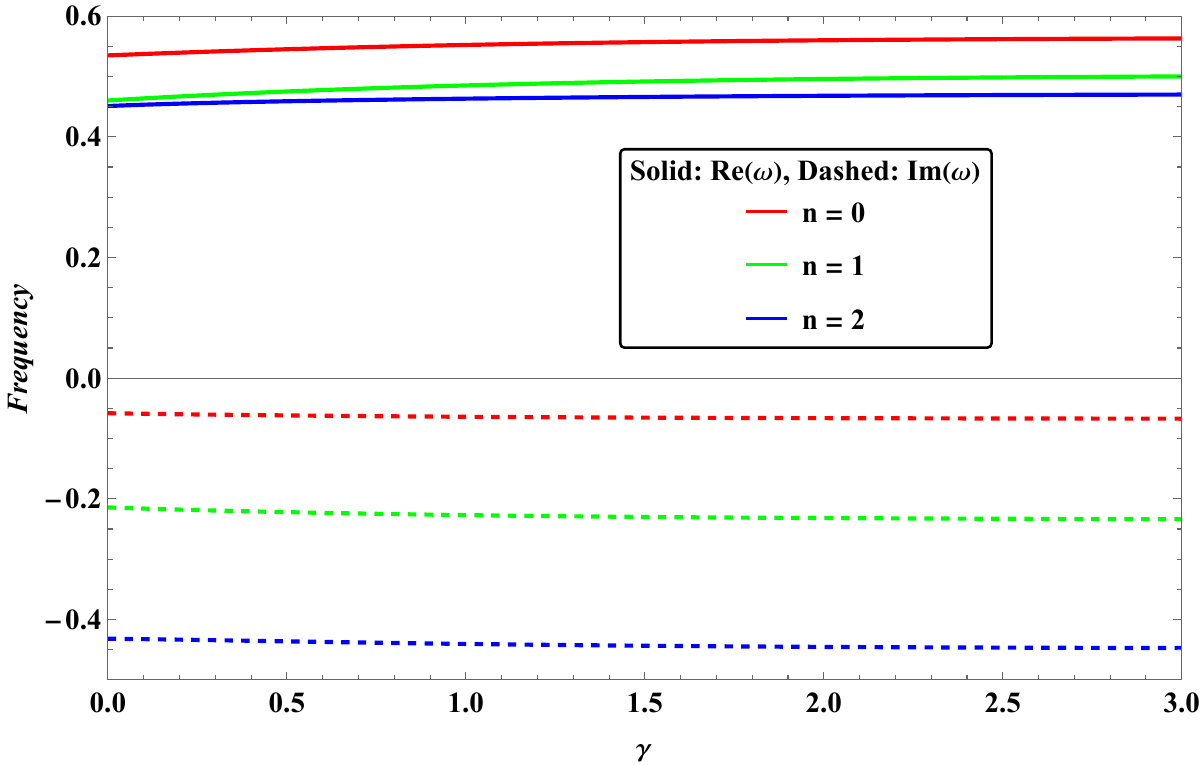}
	\end{minipage}
	\caption{Dependence of the real and imaginary parts of the quasinormal frequencies on $\gamma$ for the fundamental mode and the first two overtones, with $Q=0.8$, $\ell=0$, $l=2$, and $\mu=0.5$. Left panel: ordinary branch ($\zeta=1$). Right panel: phantom branch ($\zeta=-1$).}
	\label{gammalist}
\end{figure}

In Fig.~\ref{gammalist}, we calculate the dependence of the real and imaginary parts of the quasinormal frequencies on $\gamma$ for the fundamental mode ($n=0$) and the first two overtones ($n=1,2$), with the parameters fixed at $Q=0.8$, $\ell=0$, $l=2$, and $\mu=0.5$. The left panel corresponds to the ordinary branch ($\zeta=1$), while the right panel corresponds to the phantom branch ($\zeta=-1$). Under the influence of the ModMax deformation parameter $\gamma$, the two branches exhibit opposite monotonic behaviors in the real and imaginary parts of the quasinormal frequencies. For the ordinary branch, as $\gamma$ increases, the real part of the quasinormal frequency decreases, whereas the imaginary part increases, indicating weaker oscillations and slower damping. For the phantom branch, as $\gamma$ increases, the real part increases, whereas the imaginary part decreases, indicating stronger oscillations and faster damping. As the overtone number $n$ increases, both the real and imaginary parts of the quasinormal frequencies decrease for both branches, indicating weaker oscillations and faster damping for high overtones.

In Tables~\ref{table5} and \ref{table6}, we calculate the fundamental mode of the scalar perturbations for different values of $\gamma$ in the ordinary and phantom branches using the WKB approximation combined with the Pad\'e averaging method, with the parameters fixed at $\ell=0.3$, $\mu=0.5$, $Q=0.8$, $l=2$, and $n=0$. We find that, in the ordinary branch, the real part of the quasinormal frequency decreases monotonically with $\gamma$, whereas the imaginary part increases monotonically, indicating weaker oscillations and slower damping. In the phantom branch, the real part of the quasinormal frequency increases monotonically with $\gamma$, whereas the imaginary part decreases monotonically, indicating stronger oscillations and faster damping. The two branches exhibit opposite trends, consistent with the results shown in Fig.~\ref{gammalist}.

\begin{table}[ht]
	\centering	
	\caption[]{Quasinormal spectrum of scalar perturbations for different values of $\gamma$ in the ordinary branch ($\zeta=1$), with $\ell=0.3$, $\mu=0.5$, $Q=0.8$, $l=2$, and $n=0$.}	
		\begin{tabular*}{\textwidth}{@{\extracolsep\fill}ccccc@{\extracolsep\fill}}	\hline
			$\gamma$ & 6th WKB                   & 7th WKB                   & 12th pad\'e   average     & 13th   pad\'e  average    \\ \hline
			1        & 1.016780 $-$ 0.182075   i & 1.016740 $-$ 0.181847   i & 1.016780 $-$ 0.182047   i & 1.016812 $-$ 0.182050   i \\
			1.5      & 0.960025 $-$ 0.179082   i & 0.960017 $-$ 0.179041   i & 0.960029 $-$ 0.179055   i & 0.960038 $-$ 0.179087   i \\
			2        & 0.933041 $-$ 0.176155   i & 0.933034 $-$ 0.176118   i & 0.933050 $-$ 0.176125   i & 0.933052 $-$ 0.176119   i \\
			3        & 0.910381 $-$ 0.173038   i & 0.910373 $-$ 0.172996   i & 0.910393 $-$ 0.173008   i & 0.910392 $-$ 0.173001   i\\	\hline			
		\end{tabular*}\label{table5}	
\end{table}

\begin{table}[ht]
	\centering	
	\caption[]{Quasinormal spectrum of scalar perturbations for different values of $\gamma$ in the phantom branch ($\zeta=-1$), with $\ell=0.3$, $\mu=0.5$, $Q=0.8$, $l=2$, and $n=0$.}	
		\begin{tabular*}{\textwidth}{@{\extracolsep\fill}ccccc@{\extracolsep\fill}}	\hline
			$\gamma$ & 6th WKB                   & 7th WKB                   & 12th pad\'e   average     & 13th   pad\'e  average    \\ \hline
			1        & 0.830722 $-$ 0.157651   i & 0.830711 $-$ 0.157593   i & 0.830741 $-$ 0.157602   i & 0.830741 $-$ 0.157601   i \\
			1.5      & 0.853996 $-$ 0.162845   i & 0.853986 $-$ 0.162792   i & 0.854013 $-$ 0.162803   i & 0.854034 $-$ 0.162804   i \\
			2        & 0.870047 $-$ 0.166092   i & 0.870037 $-$ 0.166042   i & 0.870062 $-$ 0.166055   i & 0.870061 $-$ 0.166050   i \\
			3        & 0.887438 $-$ 0.169302   i & 0.887429 $-$ 0.169255   i & 0.887444 $-$ 0.169269   i & 0.887450 $-$ 0.169262   i\\	\hline			
		\end{tabular*}\label{table6}	
\end{table}

\begin{figure}[ht]
	\centering
	\begin{minipage}{0.48\textwidth}
		\centering
		\includegraphics[width=\linewidth]{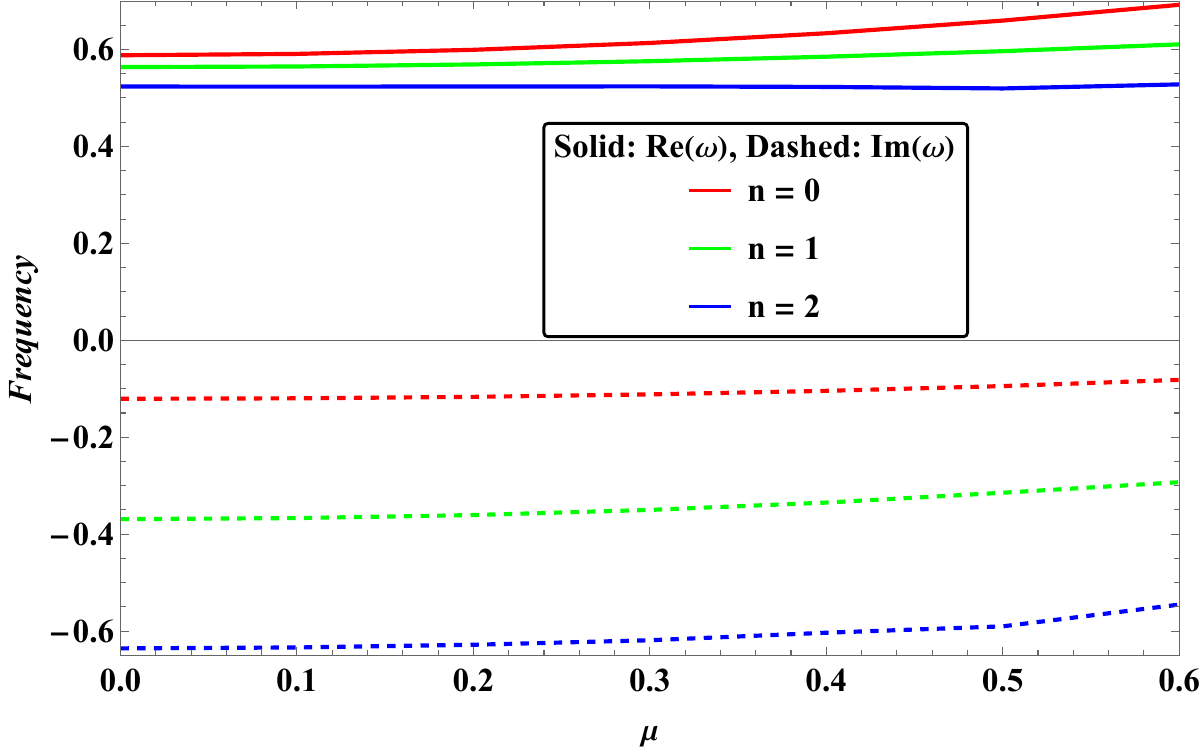}
	\end{minipage}
	\hfill
	\begin{minipage}{0.48\textwidth}
		\centering
		\includegraphics[width=\linewidth]{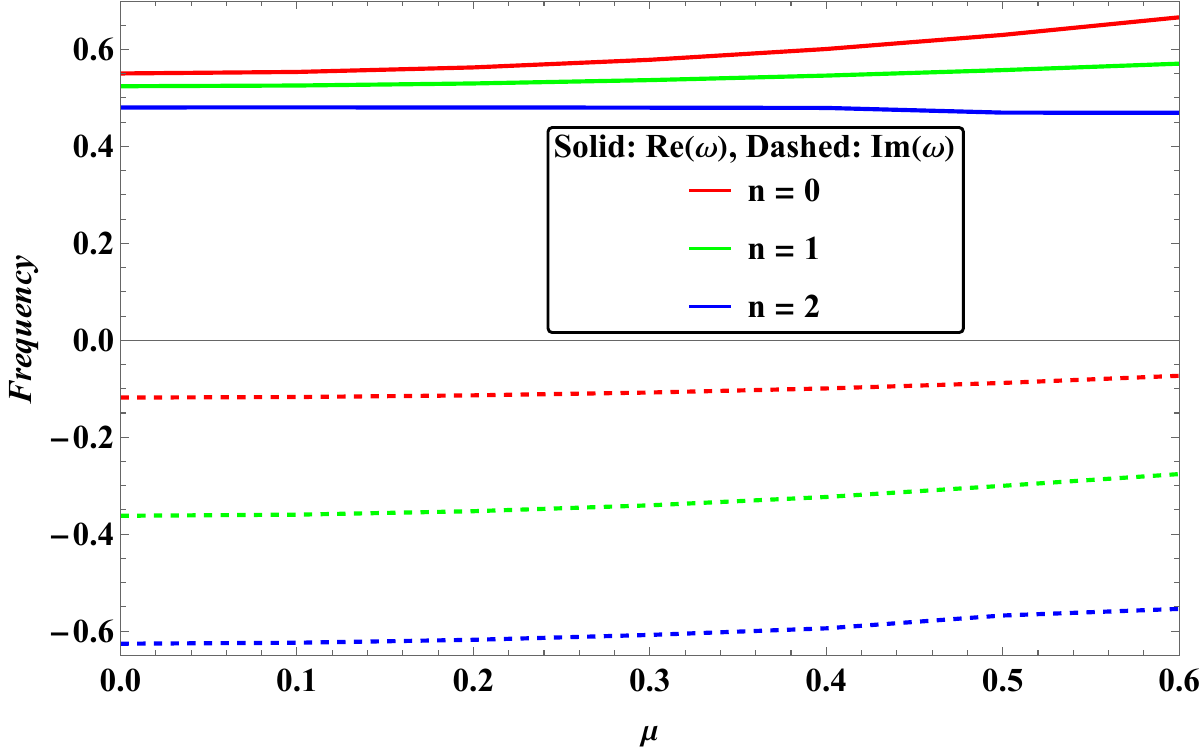}
	\end{minipage}
	\caption{Dependence of the real and imaginary parts of the quasinormal frequencies on $\mu$ for the fundamental mode and the first two overtones, with $Q=0.8$, $\gamma=1.5$, $\ell=0.1$, and $l=2$. Left panel: ordinary branch ($\zeta=1$). Right panel: phantom branch ($\zeta=-1$).}
	\label{mulist}
\end{figure}

In Fig.~\ref{mulist}, we calculate the dependence of the real and imaginary parts of the quasinormal frequencies on $\mu$ for the fundamental mode ($n=0$) and the first two overtones ($n=1,2$), with the parameters fixed at $Q=0.8$, $\gamma=1.5$, $\ell=0.1$, and $l=2$. The left panel corresponds to the ordinary branch ($\zeta=1$), while the right panel corresponds to the phantom branch ($\zeta=-1$). Under the influence of the scalar-field mass $\mu$, the two branches exhibit consistent monotonic behavior in both the real and imaginary parts of the quasinormal frequencies. As the scalar-field mass $\mu$ increases, both the real and imaginary parts of the quasinormal frequencies increase, indicating stronger oscillations and slower damping. As the overtone number $n$ increases, both the real and imaginary parts of the quasinormal frequencies decrease for both branches, indicating weaker oscillations and faster damping for high overtones. This behavior is similar to the trends obtained for different values of $\ell$ and $\gamma$.

In Tables~\ref{table7} and \ref{table8}, we calculate the fundamental mode of scalar perturbations for different values of $\mu$ in the ordinary and phantom branches using the WKB approximation combined with the Pad\'e averaging method, with the parameters fixed at $\ell=0.3$, $\gamma=2$, $Q=0.8$, $l=2$, and $n=0$. We find that both the real and imaginary parts of the quasinormal frequencies in the ordinary and phantom branches increase monotonically with $\mu$, indicating stronger oscillations and slower damping. This result is consistent with the behavior observed in Fig.~\ref{mulist}.

\begin{table}[ht]
	\centering	
	\caption[]{Quasinormal spectrum of scalar perturbations for different values of $\mu$ in the ordinary branch ($\zeta=1$), with $\ell=0.3$, $\gamma=2$, $Q=0.8$, $l=2$, and $n=0$.}	
		\begin{tabular*}{\textwidth}{@{\extracolsep\fill}ccccc@{\extracolsep\fill}}	\hline
			$\mu$ & 6th WKB                   & 7th WKB                   & 12th pad\'e   average     & 13th   pad\'e  average    \\ \hline
			0     & 0.873649 $-$ 0.200346   i & 0.873639 $-$ 0.200302   i & 0.873655 $-$ 0.200317   i & 0.873663 $-$ 0.200313   i \\
			0.3   & 0.894862 $-$ 0.191826   i & 0.894855 $-$ 0.191790   i & 0.894867 $-$ 0.191797   i & 0.894871 $-$ 0.191791   i \\
			0.6   & 0.959639 $-$ 0.164935   i & 0.959632 $-$ 0.164893   i & 0.959648 $-$ 0.164906   i & 0.959651 $-$ 0.164899   i \\
			0.99  & 1.101760 $-$ 0.086223   i & 1.104420 $-$ 0.115371   i & 1.114580 $-$ 0.092067   i & 1.113940 $-$ 0.092063   i\\ \hline				
		\end{tabular*}\label{table7}	
\end{table}

\begin{table}[ht]
	\centering	
	\caption[]{Quasinormal spectrum of scalar perturbations for different values of $\mu$ in the phantom branch ($\zeta=-1$), with $\ell=0.3$, $\gamma=2$, $Q=0.8$, $l=2$, and $n=0$.}	
		\begin{tabular*}{\textwidth}{@{\extracolsep\fill}ccccc@{\extracolsep\fill}}	\hline
			$\mu$ & 6th WKB                  & 7th WKB                   & 12th pad\'e   average     & 13th   pad\'e  average    \\ \hline
			0     & 0.80214 $-$ 0.195119   i & 0.802127 $-$ 0.195067   i & 0.802127 $-$ 0.195067   i & 0.802155 $-$ 0.195075   i \\
			0.3   & 0.82637 $-$ 0.184892   i & 0.826358 $-$ 0.18484   0i & 0.826382 $-$ 0.184854   i & 0.826385 $-$ 0.184849   i \\
			0.6   & 0.90053 $-$ 0.152627   i & 0.900522 $-$ 0.152579   i & 0.900538 $-$ 0.152590   i & 0.900545 $-$ 0.152585   i \\
			0.99  & 1.13389 $-$ 0.060581   i & 1.060680 $-$ 0.064762   i & 1.076990 $-$ 0.064868   i & 1.079220 $-$ 0.064082  i\\  \hline				
		\end{tabular*}\label{table8}	
\end{table}

Next, we calculate the quasinormal frequencies of high overtones ($n\leq l$) for angular quantum numbers $2\leq l\leq4$ using both the Pad\'e approximation and the Pad\'e averaging method, and estimate the corresponding errors, as shown in Tables~\ref{table9} and \ref{table10}. When $m=n$, the results obtained from the Pad\'e approximation and the Pad\'e averaging method agree well, indicating that, for a single Pad\'e approximation, $P_{n/m}$ with $m=n$ is generally adopted as the corresponding Pad\'e-approximated result. For high overtones, the variations in the real and imaginary parts of the quasinormal frequencies for both branches exhibit trends similar to those observed when varying $\ell$, $\gamma$, and $\mu$. As the overtone number $n$ increases, the errors can be seen to increase gradually. This further confirms that the WKB method is primarily applicable to low overtones, typically satisfying $n\leq l$. At higher overtone numbers, the accuracy of the quasinormal frequencies obtained from the WKB method gradually deteriorates and may fail.

\begin{table}[ht]
	\centering	
	\caption[]{Quasinormal spectrum of scalar perturbations for different $(n,l)$ in the ordinary branch ($\zeta=1$), with $\ell=0.3$, $\gamma=3$, $Q=0.8$, and $\mu=0.3$.}	
		\begin{tabular*}{\textwidth}{@{\extracolsep\fill}cccccccc@{\extracolsep\fill}}	\hline
			$l$                & $n$ & Pad\'e($P_{6/6}$) & Pad\'e($P_{6/7}$) & 12th   pad\'e  average & Error   estimation($\delta$) & 13th   pad\'e  average & Error   estimation($\delta$) \\ \hline
			\multirow[t]{3}{*}{2} & 0   & 0.87034 $-$ 0.18975 i             & 0.87035 $-$ 0.18975 i             & 0.87034 $-$ 0.18976 i  & $1.22409\times10^{-5}$       & 0.87035 $-$ 0.18975 i  & $4.06751\times10^{-6}$       \\
			& 1   & 0.81094 $-$ 0.59396 i             & 0.81077 $-$ 0.59391 i             & 0.81095 $-$ 0.59397 i  & $2.43234\times10^{-5}$       & 0.81089 $-$ 0.59388 i  & $1.27447\times10^{-4}$       \\
			& 2   & 0.72954 $-$ 1.04713 i             & 0.72869 $-$ 1.04715 i             & 0.73039 $-$ 1.04767 i  & $2.38122\times10^{-3}$       & 0.72919 $-$ 1.04647 i  & $1.71912\times10^{-3}$       \\
			\multirow[t]{4}{*}{3} & 0   & 1.19508 $-$ 0.19327 i             & 1.19508 $-$ 0.19327 i             & 1.19508 $-$ 0.19326 i  & $1.65061\times10^{-6}$       & 1.19508 $-$ 0.19327 i  & $4.33369\times10^{-7}$       \\
			& 1   & 1.15437 $-$ 0.59071 i             & 1.15434 $-$ 0.59069 i             & 1.15437 $-$ 0.59072 i  & $8.19181\times10^{-6}$       & 1.15436 $-$ 0.59070 i  & $1.64029\times10^{-5}$       \\
			& 2   & 1.08568 $-$ 1.01578 i             & 1.08571 $-$ 1.01579 i             & 1.08626 $-$ 1.01576 i  & $1.07396\times10^{-3}$       & 1.08578 $-$ 1.01575 i  & $2.60059\times10^{-4}$       \\
			& 3   & 1.00676 $-$ 1.47370 i             & 1.00790 $-$ 1.47393 i             & 1.00911 $-$ 1.47148 i  & $5.66685\times10^{-3}$       & 1.00860 $-$ 1.47302 i  & $3.65567\times10^{-3}$       \\
			\multirow[t]{5}{*}{4} & 0   & 1.52341 $-$ 0.19484 i             & 1.52341 $-$ 0.19484 i             & 1.52341 $-$ 0.19484 i  & $3.43926\times10^{-7}$       & 1.52341 $-$ 0.19484 i  & $4.34183\times10^{-8}$       \\
			& 1   & 1.49275 $-$ 0.59052 i             & 1.49275 $-$ 0.59052 i             & 1.49274 $-$ 0.59053 i  & $1.90499\times10^{-5}$       & 1.49275 $-$ 0.59052 i  & $1.70289\times10^{-6}$       \\
			& 2   & 1.43683 $-$ 1.00283 i             & 1.43687 $-$ 1.00284 i             & 1.43683 $-$ 1.00284 i  & $2.44176\times10^{-5}$       & 1.43688 $-$ 1.00283 i  & $5.35872\times10^{-5}$       \\
			& 3   & 1.36497 $-$ 1.43866 i             & 1.36527 $-$ 1.43853 i             & 1.36498 $-$ 1.43882 i  & $1.50027\times10^{-4}$       & 1.36543 $-$ 1.43834 i  & $8.49421\times10^{-4}$       \\
			& 4   & 1.28815 $-$ 1.90040 i             & 1.28919 $-$ 1.89928 i             & 1.28943 $-$ 1.90145 i  & $2.76884\times10^{-3}$       & 1.28992 $-$ 1.89774 i  & $6.34475\times10^{-3}$ \\  \hline   				
		\end{tabular*}\label{table9}	
\end{table}

\begin{table}[ht]
	\centering	
	\caption[]{Quasinormal spectrum of scalar perturbations for different $(n,l)$ in the phantom branch ($\zeta=-1$), with $\ell=0.3$, $\gamma=3$, $Q=0.8$, and $\mu=0.3$.}	
		\begin{tabular*}{\textwidth}{@{\extracolsep\fill}cccccccc@{\extracolsep\fill}}	\hline
			$l$                & $n$ & Pad\'e($P_{6/6}$) & Pad\'e($P_{6/7}$) & 12th   pad\'e  average & Error   estimation($\delta$) & 13th   pad\'e  average & Error   estimation($\delta$) \\ \hline
			\multirow[t]{3}{*}{2} & 0   & 0.84539 $-$ 0.18715 i             & 0.84539 $-$ 0.18715 i             & 0.84539 $-$ 0.18715 i  & $1.85327\times10^{-7}$       & 0.84539 $-$ 0.18715 i  & $2.38948\times10^{-6}$       \\
			& 1   & 0.78326 $-$ 0.58756 i             & 0.78318 $-$ 0.58761 i             & 0.78326 $-$ 0.58755 i  & $2.18972\times10^{-5}$       & 0.78325 $-$ 0.58762 i  & $7.77972\times10^{-5}$       \\
			& 2   & 0.69898 $-$ 1.03966 i             & 0.69884 $-$ 1.03957 i             & 0.69895 $-$ 1.03971 i  & $1.03382\times10^{-4}$       & 0.69917 $-$ 1.03902 i  & $1.76357\times10^{-3}$       \\
			\multirow[t]{4}{*}{3} & 0   & 1.15986 $-$ 0.19094 i             & 1.15986 $-$ 0.19094 i             & 1.15986 $-$ 0.19094 i  & $1.03897\times10^{-6}$       & 1.15986 $-$ 0.19094 i  & $2.69219\times10^{-7}$       \\
			& 1   & 1.11740 $-$ 0.58430 i             & 1.11739 $-$ 0.58429 i             & 1.11740 $-$ 0.58431 i  & $1.06567\times10^{-5}$       & 1.11740 $-$ 0.58430 i  & $7.95321\times10^{-6}$       \\
			& 2   & 1.04601 $-$ 1.00670 i             & 1.04615 $-$ 1.00680 i             & 1.04628 $-$ 1.00660 i  & $5.06946\times10^{-4}$       & 1.04622 $-$ 1.00675 i  & $2.75913\times10^{-4}$       \\
			& 3   & 0.96449 $-$ 1.46325 i             & 0.96622 $-$ 1.46380 i             & 0.96540 $-$ 1.46150 i  & $3.45856\times10^{-3}$       & 0.96673 $-$ 1.46278 i  & $4.18575\times10^{-3}$       \\
			\multirow[t]{5}{*}{4} & 0   & 1.47793 $-$ 0.19262 i             & 1.47793 $-$ 0.19262 i             & 1.47793 $-$ 0.19262 i  & $3.19643\times10^{-7}$       & 1.47793 $-$ 0.19262 i  & $6.77153\times10^{-8}$       \\
			& 1   & 1.44601 $-$ 0.58418 i             & 1.44601 $-$ 0.58417 i             & 1.44602 $-$ 0.58417 i  & $2.03746\times10^{-6}$       & 1.44601 $-$ 0.58418 i  & $2.54977\times10^{-6}$       \\
			& 2   & 1.38789 $-$ 0.99315 i             & 1.38792 $-$ 0.99318 i             & 1.38794 $-$ 0.99314 i  & $7.86052\times10^{-5}$       & 1.38793 $-$ 0.99317 i  & $6.36363\times10^{-5}$       \\
			& 3   & 1.31331 $-$ 1.42636 i             & 1.31368 $-$ 1.42669 i             & 1.31359 $-$ 1.42606 i  & $7.04284\times10^{-4}$       & 1.31386 $-$ 1.42647 i  & $9.95925\times10^{-4}$       \\
			& 4   & 1.23283 $-$ 1.88532 i             & 1.23517 $-$ 1.88640 i             & 1.23337 $-$ 1.88442 i  & $2.60981\times10^{-3}$       & 1.23595 $-$ 1.88460 i  & $7.39438\times10^{-3}$ \\  \hline    				
		\end{tabular*}\label{table10}	
\end{table}

Based on the results presented above, we find that, for the same set of parameters, the quasinormal frequencies of the two branches differ only slightly. Although the variations are relatively small, the spectra of the two branches do not completely overlap, and a finite deviation remains. For the phantom branch ($\zeta=-1$), both $\omega_R$ and $|\omega_I|$ are smaller than those of the ordinary branch ($\zeta=+1$), indicating a lower oscillation frequency and slower damping in the phantom branch. The ModMax deformation parameter $\gamma$ regulates the effective charge through the factor $e^{-\gamma}$. In the ordinary branch, increasing $\gamma$ effectively suppresses the contribution of the effective charge and shifts the geometry toward the Schwarzschild-KR limit. In the phantom branch, an increase in $\gamma$ likewise suppresses the contribution of the phantom charge. However, as $\gamma$ increases, the quasinormal frequencies of the ordinary branch ($\zeta=+1$) and the phantom branch ($\zeta=-1$) exhibit opposite trends. For the massive scalar field, both branches exhibit enhanced oscillations accompanied by slower damping as the scalar-field mass increases. The above results are obtained from the frequency-domain analysis. In the following section, we further investigate the time-domain evolution.

\section{Time-Domain Evolution}\label{time domain}	
In this section, we employ the finite-difference method to calculate the time-domain evolution and investigate the effects of the model parameters on the quasinormal modes and late-time tails of the black hole. By performing time-domain integration of $\Psi(t,r_*)$ at a fixed radial position $r_*$, we obtain the corresponding time-domain profiles. For convenience in the subsequent calculations, we rewrite the wave equation~\eqref{tortoise} as
\begin{equation}\label{eq.wave}
	\frac{\partial^2\Psi}{\partial t^2}-\frac{\partial^2\Psi}{\partial r_{*}^2}+V(r_*)\Psi=0.
\end{equation}
The finite-difference method provides an effective approach for performing the time-domain integration. Introducing the null coordinates $u=t-r_*$ and $v=t+r_*$, Eq.~\eqref{eq.wave} can be rewritten as
\begin{equation}\label{wave1}
	\left(4\frac{\partial^2}{\partial u\partial v}+V(u,v)\right)\Psi(u,v)=0.
\end{equation}
To efficiently integrate Eq.~\eqref{wave1}, we employ the discretized integration method~\cite{PhysRevD.102.024076,PhysRevD.64.044024},
\begin{equation}
	\Psi(N)=\Psi(W)+\Psi(E)-\Psi(S)-h^2\frac{V(W)\Psi(W)+V(E)\Psi(E)}{8}+O(h^4).
\end{equation}
Here, we consider the following points on the $u$-$v$ grid with grid spacing $h$: $N=(u+h,v+h)$, $W=(u+h,v)$, $E=(u,v+h)$, and $S=(u,v)$. This discretization scheme enables an efficient numerical integration of the wave equation while maintaining the required numerical accuracy. Without loss of generality, we choose a Gaussian wave packet on one of the two null surfaces as the initial condition~\cite{Macedo_2018,doi:10.1142/S0218271820410060,Corr_a_2024}, namely, $u=u_0$ and $v=v_0$:
\begin{equation}
	\Psi(u=u_0,v)=A\exp\left[-\frac{(v-v_c)^2}{2\sigma^2}\right],\quad
	\Psi(u,v=v_0)=0,
\end{equation}
where we set $A=1$, $v_c=10$, $\sigma=\sqrt{2}$, and $r_*=50$. We construct a computational grid covering the ranges $u\in[-10,800]$ and $v\in[10,800]$, with a grid spacing of $h=1/10$. The evolution of the quasinormal modes is insensitive to the choice of initial conditions and to sufficiently small values of $h$. In this way, we calculate the time-domain evolution of the black hole under massive scalar-field perturbations.

\begin{figure}[ht]
 	\centering
 	\begin{minipage}{0.48\textwidth}
 		\centering
 		\includegraphics[width=\linewidth]{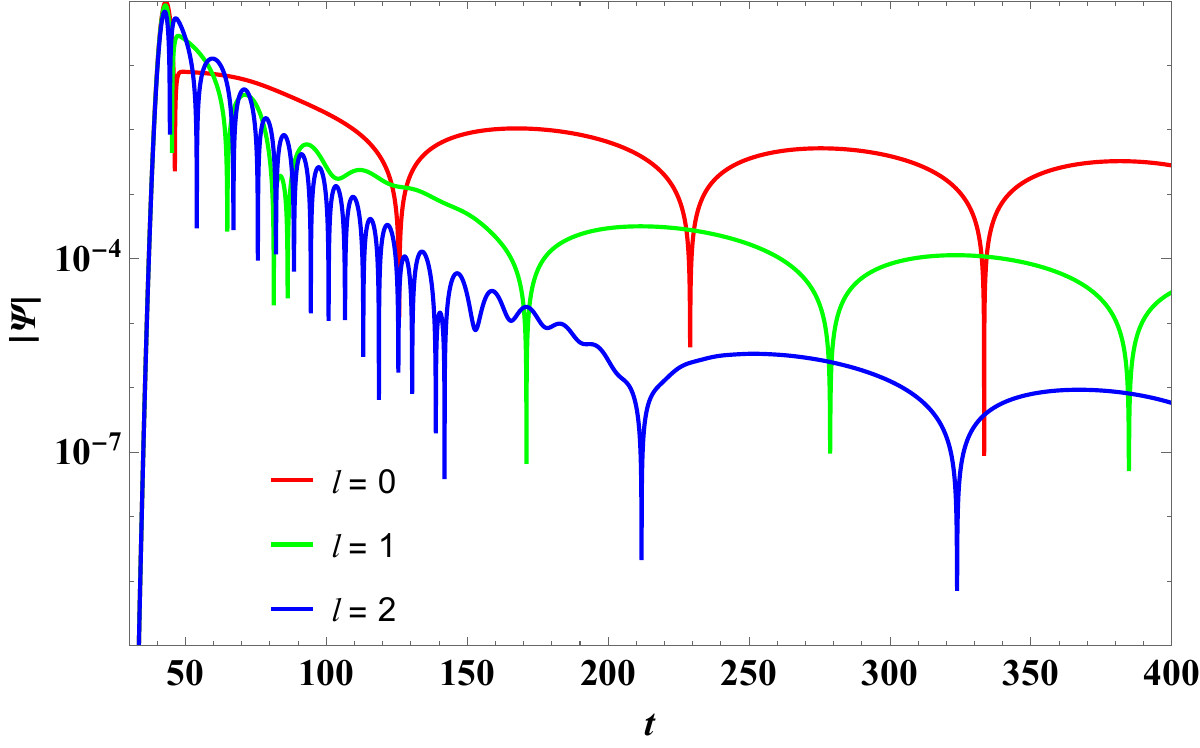}
 	\end{minipage}
 	\hfill
 	\begin{minipage}{0.48\textwidth}
 		\centering
 		\includegraphics[width=\linewidth]{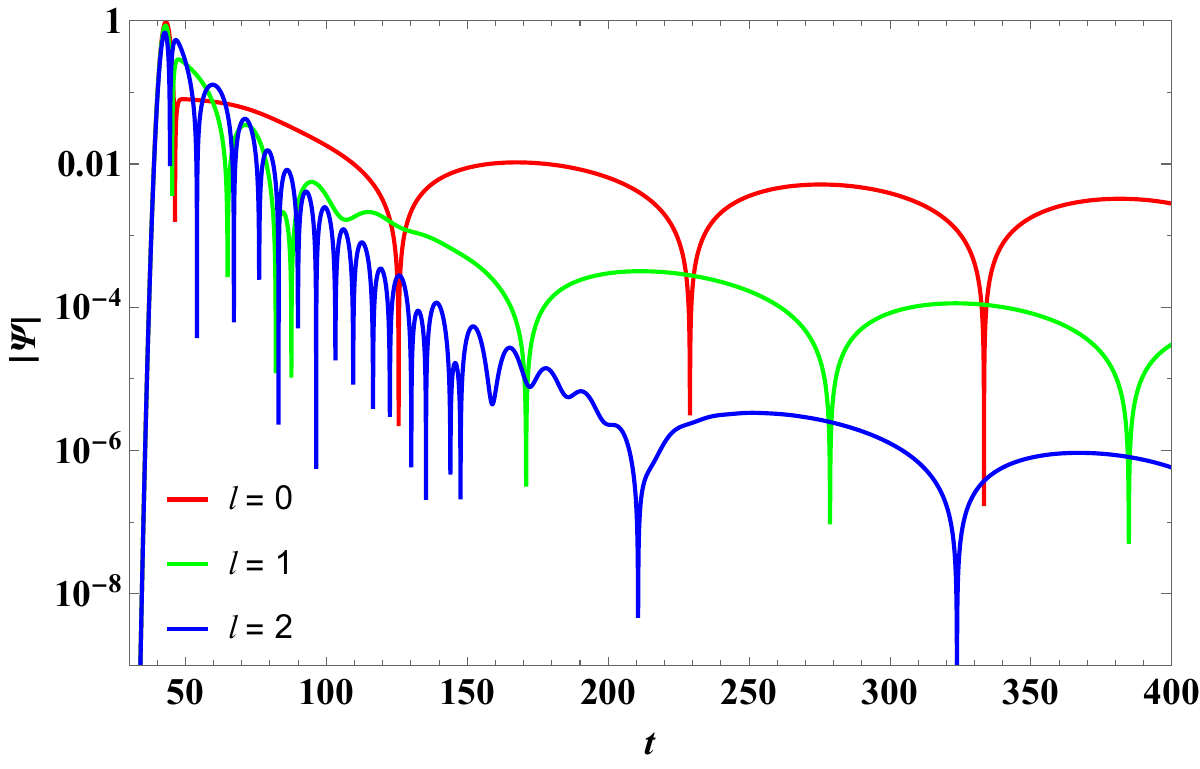}
 	\end{minipage}
 	\caption{Semilogarithmic plots of the time-domain evolution of the massive scalar field for different angular quantum numbers $l=0,1,2$, with $\ell=0.01$, $\gamma=1$, $Q=0.8$, and $\mu=0.03$. Left panel: ordinary branch ($\zeta=1$). Right panel: phantom branch ($\zeta=-1$).}
 	\label{fig.l time}
 \end{figure}

In Fig.~\ref{fig.l time}, we present the semilogarithmic plots of the time-domain evolution of the massive scalar field for different angular quantum numbers $l=0,1,2$, with the parameters fixed at $\ell=0.01$, $\gamma=1$, $Q=0.8$, and $\mu=0.03$. The time-domain evolution of both branches of the KR-ModMax black hole can be clearly observed. As shown in the figure, the duration of the ringdown phase increases with $l$, the $l=0$ mode enters the late-time tail stage first, followed by the $l=1$ mode, while the $l=2$ mode enters the late-time tail stage last. This behavior is observed for both branches. However, the damping behavior of the two branches is not identical. The phantom branch enters the late-time tail stage slightly later than the ordinary branch, indicating that the magnitude of the imaginary part of the quasinormal frequencies $|\omega_I|$ is smaller for the phantom branch than for the ordinary branch. Therefore, the phantom branch exhibits slightly weaker damping than the ordinary branch.

\begin{figure}[h]
 	\centering
 	\begin{minipage}{0.48\textwidth}
 		\centering
 		\includegraphics[width=\linewidth]{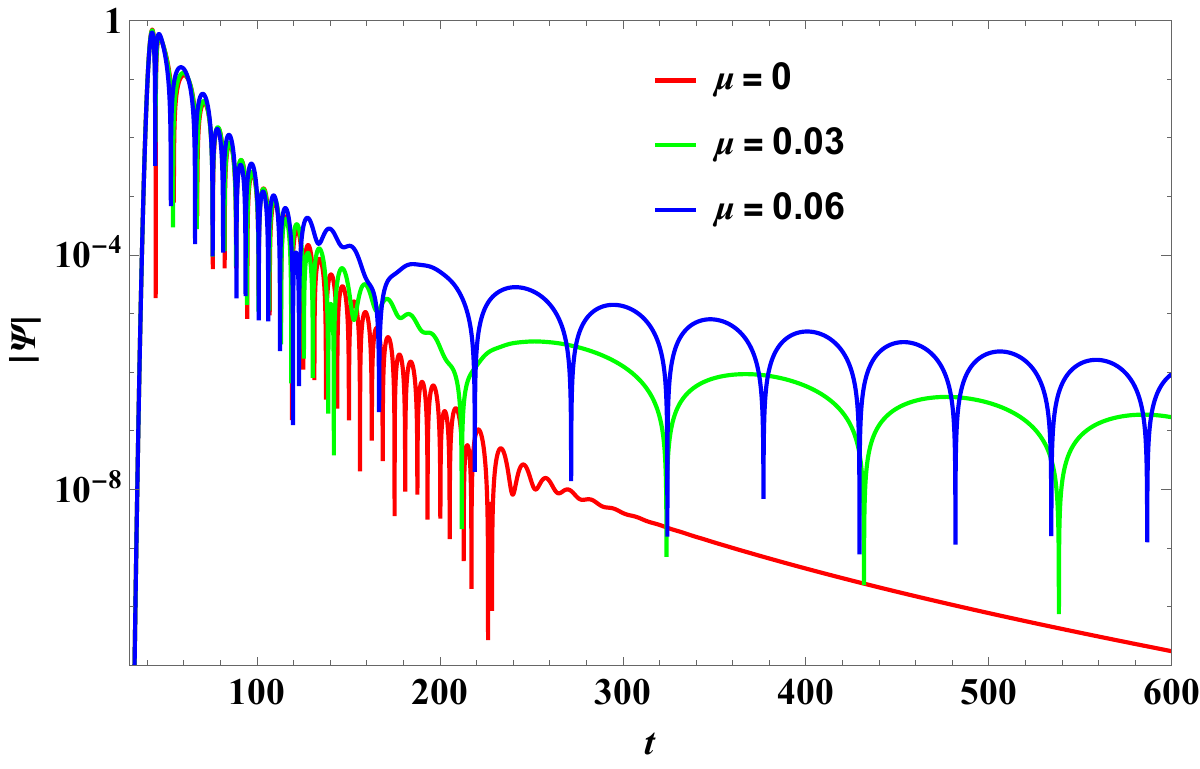}
 	\end{minipage}
 	\hfill
 	\begin{minipage}{0.48\textwidth}
 		\centering
 		\includegraphics[width=\linewidth]{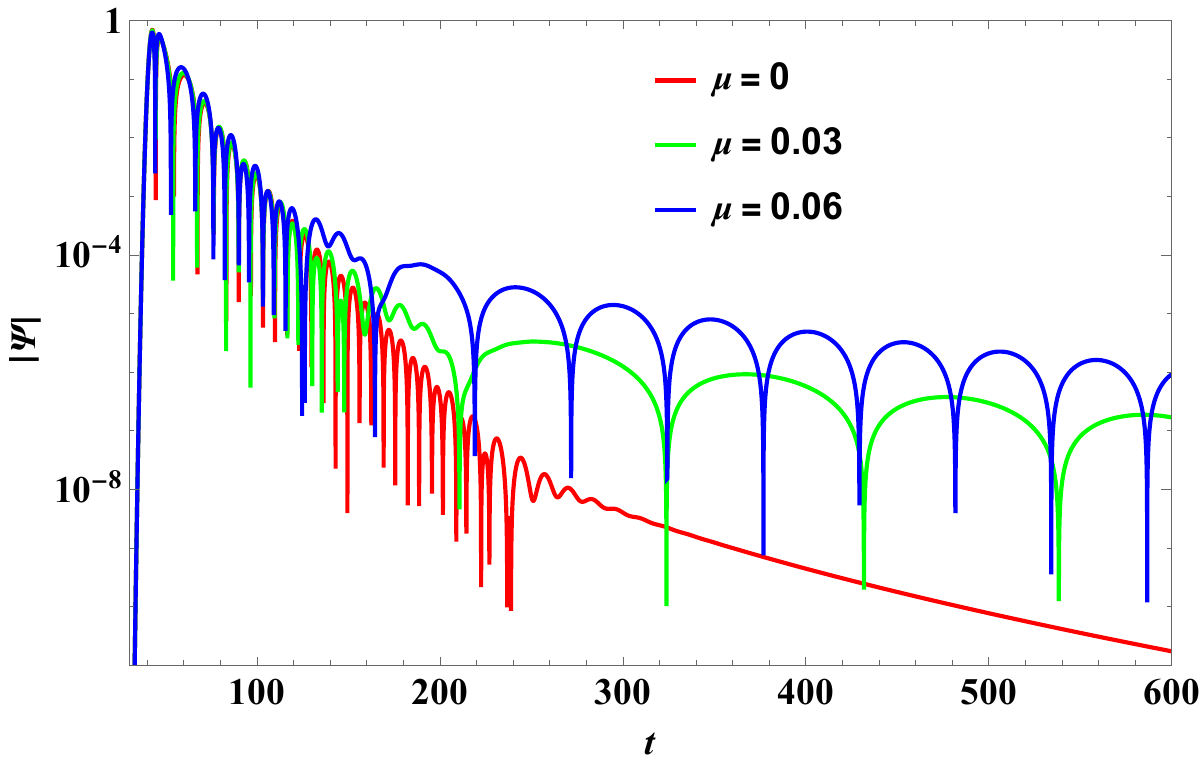}
 	\end{minipage}
 	\caption{Semilogarithmic plots of the time-domain evolution of the scalar field for different scalar-field masses $\mu=0,0.03,0.06$, with $\ell=0.01$, $\gamma=1$, $Q=0.8$, and $l=2$. Left panel: ordinary branch ($\zeta=1$). Right panel: phantom branch ($\zeta=-1$).}
 	\label{fig.mu time}
 \end{figure}

As shown in Fig.~\ref{fig.mu time}, we present the semilogarithmic plots of the time-domain evolution of the scalar field for different scalar-field masses $\mu=0,0.03,0.06$, with the parameters fixed at $\ell=0.01$, $\gamma=1$, $Q=0.8$, and $l=2$. We observe that, compared with the massive scalar field, the massless scalar field exhibits the longest ringdown duration, enters the power-law tail stage at the latest time, and decays more slowly, resulting in a significantly longer-lasting tail stage. For the massive scalar field, as $\mu$ increases, the duration of the ringdown phase becomes shorter, while the oscillations in the time-domain waveform become faster. At late times, the waveform transitions into an oscillatory decay. As the scalar-field mass increases, the exponential-decay behavior emerges earlier, while the tail stage persists for a longer duration. This behavior is consistent with the frequency-domain result that increasing the scalar-field mass leads to stronger oscillations and slower damping. Both branches exhibit the same qualitative behavior. Overall, the time-domain profiles show that the phantom branch enters the late-time tail stage later than the ordinary branch, indicating that the damping rate of the phantom branch is smaller than that of the ordinary branch.

Furthermore, we observe a significant difference between the time-domain profiles of massless and massive scalar fields, particularly in the late-time tail stage, where their decay behaviors are fundamentally distinct. For a massless scalar field, the late-time decay is described by Price's law and exhibits a purely power-law decay, with the amplitude decreasing monotonically as a power of time without oscillations. In contrast, the late-time decay of a massive scalar field is considerably more complicated, exhibiting an oscillatory-decay tail that approaches a universal decay rate at very late times.
 
\begin{figure}[h]
 	\centering
 	\begin{minipage}{0.48\textwidth}
 		\centering
 		\includegraphics[width=\linewidth]{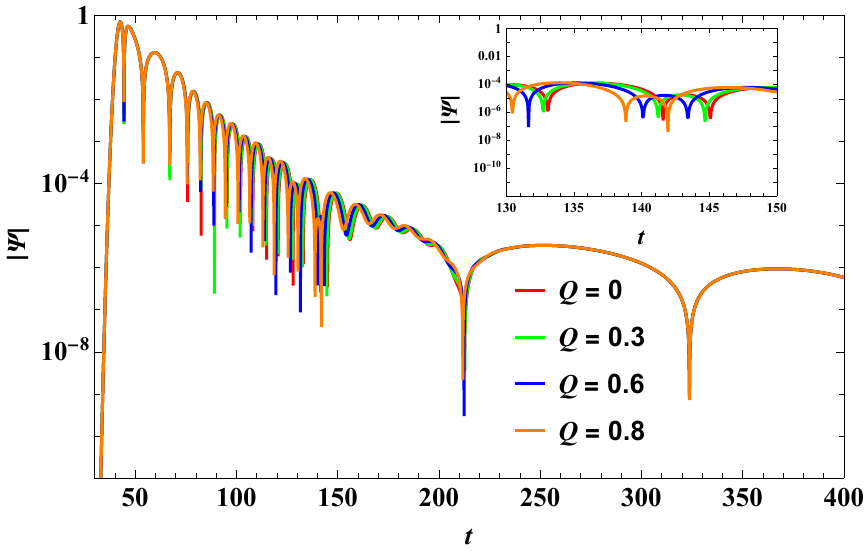}
 	\end{minipage}
 	\hfill
 	\begin{minipage}{0.48\textwidth}
 		\centering
 		\includegraphics[width=\linewidth]{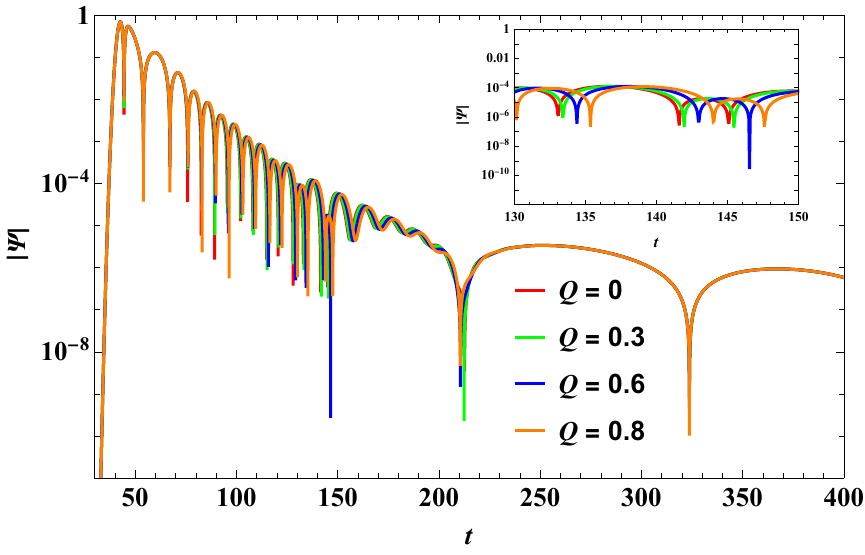}
 	\end{minipage}
 	\caption{Semilogarithmic plots of the time-domain evolution of the massive scalar field for different charge values $Q=0,0.3,0.6,0.8$, with $\ell=0.01$, $\gamma=1$, $l=2$, and $\mu=0.03$. Left panel: ordinary branch ($\zeta=1$). Right panel: phantom branch ($\zeta=-1$).}
 	\label{fig.Q time}
 \end{figure}

In Fig.~\ref{fig.Q time}, we present the semilogarithmic plots of the time-domain evolution of the massive scalar field for different charge values $Q=0,0.3,0.6,0.8$, with the parameters fixed at $\ell=0.01$, $\gamma=1$, $l=2$, and $\mu=0.03$. We observe that, in the ordinary branch, the damping becomes faster as $Q$ increases, and the waveform enters the oscillatory tail stage earlier, indicating an increase in the magnitude of the imaginary part of the quasinormal frequencies $|\omega_I|$. In contrast, in the phantom branch, the damping becomes slower with increasing $Q$, and the waveform enters the oscillatory tail stage at a later time, indicating a decrease in $|\omega_I|$. Thus, the two branches exhibit opposite trends as the charge increases. Overall, the time-domain profiles show that the phantom branch enters the late-time tail stage later than the ordinary branch, which is consistent with the results obtained from the frequency-domain analysis.
 
\begin{figure}[h]
 	\centering
 	\begin{minipage}{0.48\textwidth}
 		\centering
 		\includegraphics[width=\linewidth]{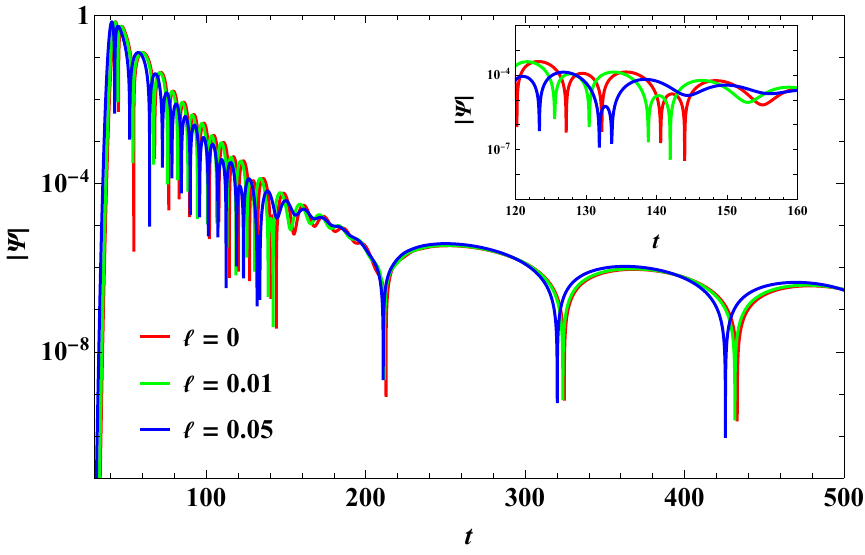}
 	\end{minipage}
 	\hfill
 	\begin{minipage}{0.48\textwidth}
 		\centering
 		\includegraphics[width=\linewidth]{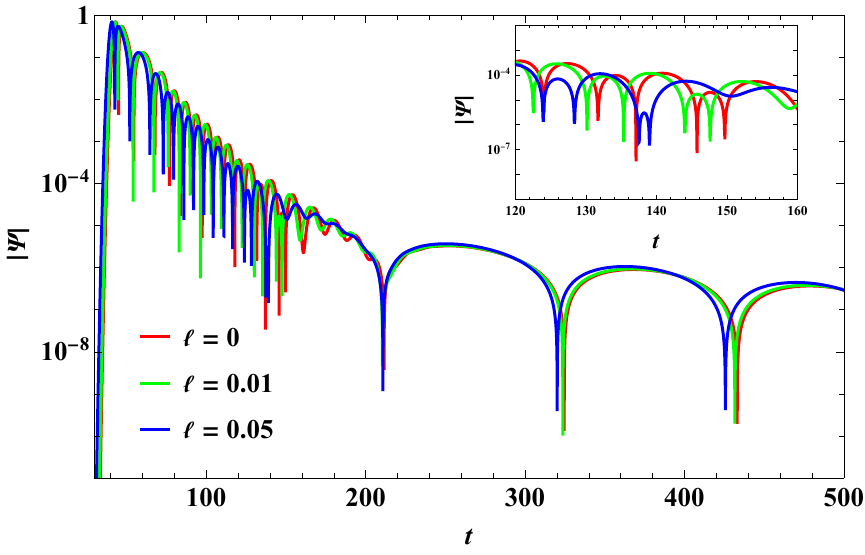}
 	\end{minipage}
 	\caption{Semilogarithmic plots of the time-domain evolution of the massive scalar field for different values of the Lorentz-symmetry-breaking (LSB) parameter $\ell=0,0.01,0.05$, with $\gamma=1$, $Q=0.8$, $l=2$, and $\mu=0.03$. Left panel: ordinary branch ($\zeta=1$). Right panel: phantom branch ($\zeta=-1$).}
 	\label{fig.ell time}
 \end{figure}

As shown in Fig.~\ref{fig.ell time}, we present the semilogarithmic plots of the time-domain evolution of the massive scalar field for different values of the Lorentz-symmetry-breaking (LSB) parameter $\ell=0,0.01,0.05$, with the parameters fixed at $\gamma=1$, $Q=0.8$, $l=2$, and $\mu=0.03$. We observe that, as the LSB parameter increases, the damping becomes faster, and the time-domain evolution of both branches enters the oscillatory tail stage earlier, indicating an increase in the magnitude of the imaginary part of the quasinormal frequencies $|\omega_I|$. Meanwhile, the ringdown duration becomes shorter with increasing $\ell$, indicating enhanced oscillations during the quasinormal-mode-dominated stage and an increase in the real part of the quasinormal frequencies $\omega_R$. These observations are consistent with the results obtained from the frequency-domain analysis. The phantom branch still enters the late-time tail stage later than the ordinary branch.
 
\begin{figure}[h]
 	\centering
 	\begin{minipage}{0.48\textwidth}
 		\centering
 		\includegraphics[width=\linewidth]{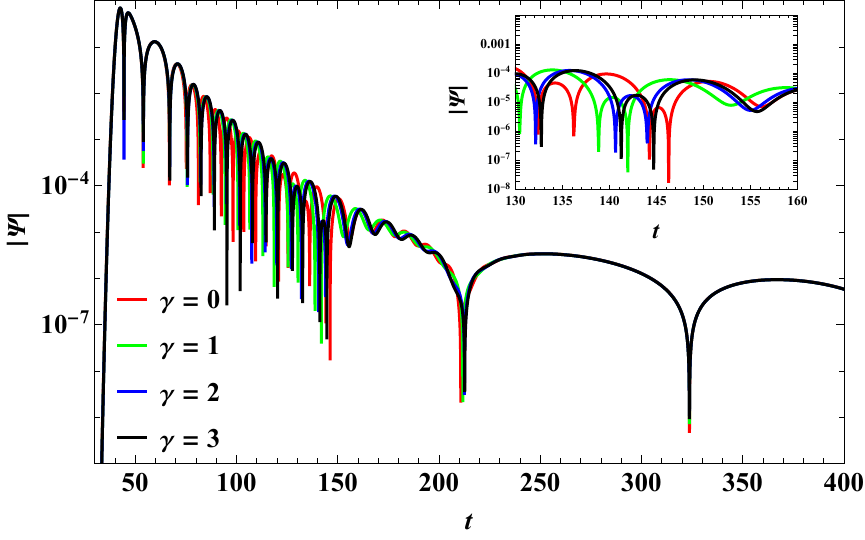}
 	\end{minipage}
 	\hfill
 	\begin{minipage}{0.48\textwidth}
 		\centering
 		\includegraphics[width=\linewidth]{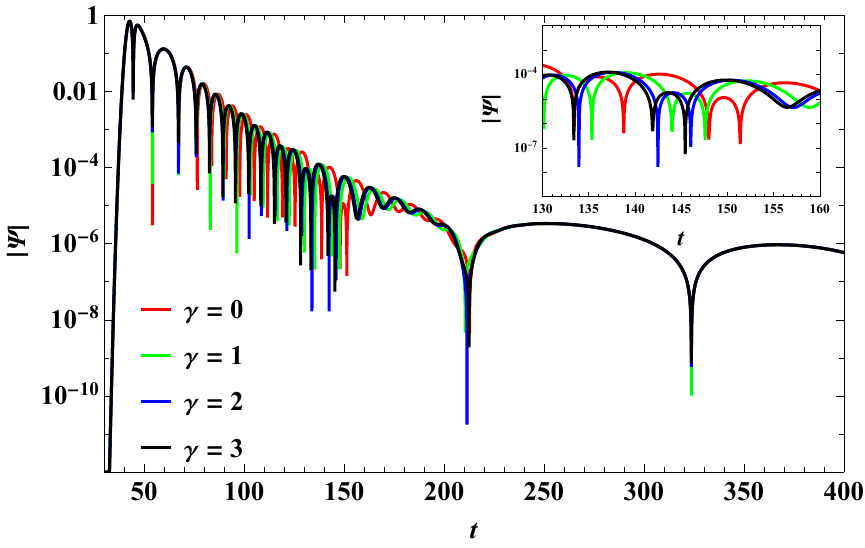}
 	\end{minipage}
 	\caption{Semilogarithmic plots of the time-domain evolution of the massive scalar field for different values of the ModMax deformation parameter $\gamma=0,1,2,3$, with $\ell=0.01$, $Q=0.8$, $l=2$, and $\mu=0.03$. Left panel: ordinary branch ($\zeta=1$). Right panel: phantom branch ($\zeta=-1$).}
 	\label{fig.gamma time}
 \end{figure}

In Fig.~\ref{fig.gamma time}, we present the semilogarithmic plots of the time-domain evolution of the massive scalar field for different values of the ModMax deformation parameter $\gamma=0,1,2,3$, with the parameters fixed at $\ell=0.01$, $Q=0.8$, $l=2$, and $\mu=0.03$. From the time-domain profiles, we observe that, in the ordinary branch, the damping becomes slower as $\gamma$ increases, and the waveform enters the oscillatory tail stage at a later time, indicating a decrease in the magnitude of the imaginary part of the quasinormal frequencies $|\omega_I|$. In contrast, in the phantom branch, the damping becomes faster with increasing $\gamma$, and the waveform enters the oscillatory tail stage earlier, indicating an increase in $|\omega_I|$. These results are consistent with those obtained from the frequency-domain analysis. The phantom branch also enters the late-time tail stage later than the ordinary branch.
 
\begin{figure}[h!]
	\centering
	\begin{minipage}{0.48\textwidth}
		\centering
		\includegraphics[width=\linewidth]{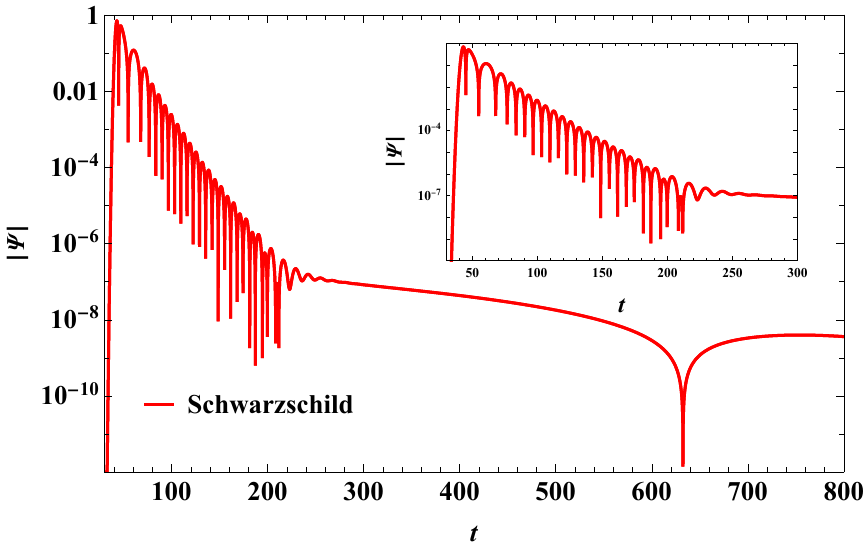}
	\end{minipage}
	\hfill
	\begin{minipage}{0.48\textwidth}
		\centering
		\includegraphics[width=\linewidth]{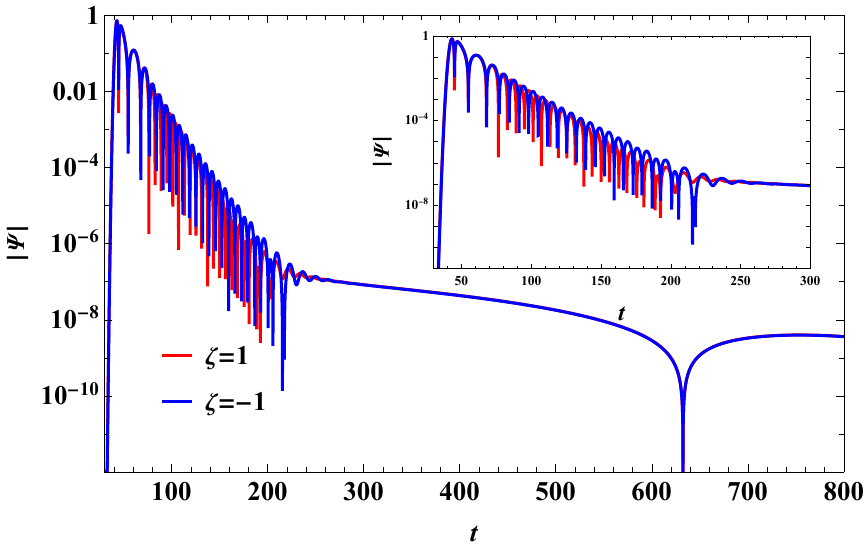}
	\end{minipage}
	\caption{Semilogarithmic plots of the time-domain evolution of the massive scalar field for different branches. Left panel: $\ell=0$, $Q=0$, $\gamma=0$, $l=2$, and $\mu=0.01$, for which both the ordinary branch ($\zeta=1$) and the phantom branch ($\zeta=-1$) of the KR-ModMax black hole reduce to the Schwarzschild black hole. Right panel: $\ell=0$, $Q=0.6$, $\gamma=0$, $l=2$, and $\mu=0.01$, for which the ordinary branch ($\zeta=1$) of the KR-ModMax black hole reduces to the Reissner-Nordström (RN) black hole. Red curves: ordinary branch ($\zeta=1$); blue curves: phantom branch ($\zeta=-1$).}
	\label{fig.limit time}
\end{figure}

When $\ell=0$, $Q=0$, and $\gamma=0$, both the ordinary branch ($\zeta=1$) and the phantom branch ($\zeta=-1$) of the KR-ModMax black hole reduce to the Schwarzschild black hole. In the left panel of Fig.~\ref{fig.limit time}, we present the semilogarithmic plot of the time-domain evolution of a massive scalar field in the Schwarzschild spacetime, with the parameters fixed at $l=2$ and $\mu=0.01$. From the time-domain profiles, we likewise observe that the late-time tail of the massive scalar field exhibits an oscillatory decay rather than a purely power-law decay. When $\ell=0$, $Q\neq0$, and $\gamma=0$, the ordinary branch ($\zeta=1$) of the KR-ModMax black hole reduces to the Reissner-Nordström (RN) black hole. The corresponding time-domain profile is shown by the red curve in the right panel of Fig.~\ref{fig.limit time}, with $l=2$, $\mu=0.01$, and $Q=0.6$. The time-domain profile of the phantom branch ($\zeta=-1$) is shown by the blue curve in the right panel of Fig.~\ref{fig.limit time}.

By comparing the time-domain profiles of the Schwarzschild and Reissner-Nordström (RN) black holes for a massive scalar field, we find that the Schwarzschild black hole enters the late-time tail stage later than the RN black hole. This indicates that the magnitude of the imaginary part of the quasinormal frequencies for the Schwarzschild black hole is smaller than that for the RN black hole. As shown in Table~\ref{table1}, the magnitude of the imaginary part of the quasinormal frequencies for $Q=0$ is smaller than that for $Q\neq0$, indicating that the Schwarzschild black hole exhibits slower damping and enters the late-time tail stage at a later time. This result is consistent with the time-domain analysis. From the time-domain profiles in the right panel of Fig.~\ref{fig.limit time}, we observe that the phantom branch of the KR-ModMax black hole exhibits slower damping than the RN black hole and enters the late-time tail stage at a later time. A comparison of Tables~\ref{table1} and \ref{table2} shows that the magnitude of the imaginary part of the quasinormal frequencies for the phantom branch of the KR-ModMax black hole is smaller than that for the RN black hole, indicating weaker damping in the phantom branch. This result further confirms the conclusion obtained from the time-domain analysis.

In this section, we have investigated the time-domain evolution of the ordinary and phantom branches of the KR-ModMax black hole for different values of the parameters $l$, $\mu$, $Q$, $\ell$, and $\gamma$, and analyzed their effects on the time-domain evolution of the two branches. In particular, the effects of massive and massless scalar fields on the time-domain evolution are distinct, with significant differences emerging especially during the late-time tail stage. The ModMax deformation parameter $\gamma$ and the charge $Q$ exhibit opposite effects on the time-domain evolution of the ordinary and phantom branches, whereas the other parameters considered in this work lead to qualitatively consistent trends in the two branches. Meanwhile, we further cross-check the time-domain results against those obtained from the frequency-domain analysis. The consistency between the time-domain and frequency-domain results provides an additional validation of our findings and enhances the reliability of our analysis.
	
\section{Conclusions and discussions}\label{conclusion}	
In this work, we have investigated the quasinormal modes of the KR-ModMax black hole in the presence of a massive scalar field. We have calculated the quasinormal frequencies using the WKB method combined with Pad\'e approximants and numerically simulated the time-domain evolution of the massive scalar field in the KR-ModMax black-hole spacetime using the finite-difference method. We have obtained the time-domain waveforms of the ordinary and phantom branches for different parameter values and analyzed the effects of the model parameters on the quasinormal modes. The responses of the ordinary and phantom branches to variations in the model parameters are not completely identical: some parameters lead to qualitatively consistent trends in the two branches, whereas others produce opposite trends. When $Q=0$, the ordinary and phantom branches become degenerate and reduce to the same branch, indicating that the distinction between the ordinary and phantom branches disappears in this case.

For high overtones and large angular quantum numbers, the two branches exhibit consistent trends in their quasinormal frequencies, similar to the effects of the LSB parameter $\ell$ and the scalar-field mass $\mu$ on the quasinormal spectrum. In contrast, the ModMax deformation parameter $\gamma$ and the charge $Q$ lead to opposite trends in the quasinormal frequencies of the ordinary and phantom branches. Among the parameters considered, the LSB parameter $\ell$ has the most pronounced effect on the quasinormal spectrum. In the frequency domain, a clear variation in both the real and imaginary parts of the quasinormal frequencies is observed as $\ell$ increases. This behavior can be attributed to the presence of the LSB parameter $\ell$, which modifies the asymptotic structure of the spacetime and consequently the asymptotic boundary conditions for the quasinormal modes. This modification directly leads to shifts in the quasinormal frequencies, including both the oscillation frequency and the damping rate. For the scalar-field mass, an increase in $\mu$ raises the height of the effective-potential peak, thereby shifting the quasinormal frequencies. The time-domain evolution is particularly sensitive to the scalar-field mass $\mu$, with even small variations in $\mu$ producing significant changes in the ringdown and late-time tail. The transition from the ringdown stage to the late-time tail can be clearly identified only for relatively small values of $\mu$. For larger scalar-field masses, the ringdown signal overlaps or merges with the subsequent oscillatory tail in the time-domain waveform, making the two stages difficult to distinguish clearly.

Unlike the massless case, the late-time tail of a massive scalar field exhibits an oscillatory power-law decay, whereas the massless field is characterized by a purely power-law tail at late times. The mass term introduces dispersion, transforming the nonoscillatory power-law tail into an oscillatory tail, indicating that the scalar-field mass plays a significant role in the late-time evolution. The quasinormal frequencies of the massive scalar field also differ from those in the massless case. If a massive scalar field is present in the vicinity of a black hole, the frequency and damping time of the ringdown signal may consequently undergo observable shifts. As $\mu$ increases, the imaginary part of the quasinormal frequency approaches zero, suggesting the emergence of quasibound or quasiresonant modes. In the KR-ModMax black-hole spacetime, the critical scalar-field mass depends on the LSB parameter $\ell$, the ModMax deformation parameter $\gamma$, the charge $Q$, and the choice of branch. This dependence provides a potential means of distinguishing the two branches through long-lived ringdown signals. The critical scalar-field mass therefore offers an important window into black-hole stability and late-time evolution, while its branch dependence may provide an additional probe for distinguishing the ordinary and phantom branches.

Since the LSB parameter $\ell$ significantly modifies the damping rate, Lorentz-symmetry-breaking may directly affect the duration of the ringdown phase following a black-hole merger. The Lorentz-symmetry-breaking effect primarily modulates the damping rate rather than altering the oscillatory nature of the ringdown. This provides a well-defined target for searching for signatures of Lorentz-symmetry-breaking in gravitational-wave data from detectors such as LIGO and Virgo.

In the limits $\ell \to 0$ and $\gamma \to 0$, the phantom branch of the KR-ModMax black hole exhibits slower damping than the Reissner-Nordström (RN) black hole, with a smaller magnitude of the imaginary part of the quasinormal frequencies. In the time domain, this behavior manifests as a later transition into the late-time tail stage. Meanwhile, the phantom branch of the KR-ModMax black hole approaches the Schwarzschild black hole, and their time-domain evolution profiles are highly similar. This implies that the ringdown signal of the phantom branch persists for a longer duration. If future gravitational-wave observations achieve sufficient precision, differences in the damping time may provide a potential probe for distinguishing the phantom branch from the RN black hole.

The conclusions obtained in this work have been cross-validated through time-domain numerical simulations and frequency-domain quasinormal-mode analyses. The two approaches show strong consistency in key features, including the quasinormal frequencies, damping rates, and late-time tails, supporting the validity and reliability of our results. The above analysis provides complementary time-domain and frequency-domain perspectives for understanding the intermediate- and late-time evolution of massive scalar fields in the KR-ModMax black-hole spacetime. It also provides a useful reference for further investigations of Lorentz-symmetry-breaking through black-hole quasinormal modes.

\begin{acknowledgments}
This work is supported by Yunnan Xingdian Talent Support Program - Young Talent Project, and Yunnan Fundamental Research Projects (Grant No. 202301AS070029).
\end{acknowledgments}	
	
\bibliography{refs}
	
\end{document}